%% file: sample631_arxiv.tex
\documentclass[twocolumn,trackchanges]{aastex701}

\usepackage{graphicx}
\usepackage{adjustbox}
\usepackage{longtable}
\usepackage{booktabs}
\usepackage{xcolor}
\usepackage{array}
\usepackage{amsmath}

\begin{document}

\title{The Solar Neighborhood LVII: The RKSTAR Catalog of the Nearest 4466 K Dwarf Systems and 1076 of Their Wide Companions}

\author[0009-0006-4398-4654]{Tim M.~Johns}
\affiliation{Department of Physics and Astronomy, Georgia State University, Atlanta, GA 30303, USA}
\affiliation{RECONS Institute, Chambersburg, PA 17201, USA}
\email{tjohns6@gsu.edu}

\author[0009-0009-2960-4020]{Madison R.~LeBlanc}
\affiliation{Department of Physics and Astronomy, Georgia State University, Atlanta, GA 30303, USA}
\affiliation{RECONS Institute, Chambersburg, PA 17201, USA}
\affiliation{NSF Graduate Research Fellow}
\email{mleblanc@gsu.edu}  

\author[0000-0002-9061-2865]{Todd J.~Henry}
\affiliation{RECONS Institute, Chambersburg, PA 17201, USA}
\email{toddhenry28@gmail.com}  

\author[0009-0006-9244-3707]{Sebastián Carrazco-Gaxiola}
\affiliation{Department of Physics and Astronomy, Georgia State University, Atlanta, GA 30303, USA}
\affiliation{RECONS Institute, Chambersburg, PA 17201, USA}
\email{jcarrazcogaxiola1@gsu.edu}

\author[0000-0003-1324-0495]{Leonardo A.~Paredes}
\affiliation{RECONS Institute, Chambersburg, PA 17201, USA}
\affiliation{University of Arizona, 1200 E University Blvd, Tucson, AZ 85721, USA}
\email{lparedes@arizona.edu}

\author[0000-0003-4568-2079]{Hodari-Sadiki Hubbard-James}
\affiliation{Department of Physics and Astronomy, Agnes Scott College,
141 E College Ave, Decatur, GA 30030, USA}
\affiliation{RECONS Institute, Chambersburg, PA 17201, USA}
\email{hjames@agnesscott.edu}

\author[0000-0002-1864-6120]{Wei-Chun Jao}
\affiliation{Department of Physics and Astronomy, Georgia State University, Atlanta, GA 30303, USA}
\affiliation{RECONS Institute, Chambersburg, PA 17201, USA}
\email{wjao6@gsu.edu}

\begin{abstract}

Here we present the RKSTAR (RECONS K STAR) catalog, a 50 pc volume-limited sample of 4466 stellar systems with K dwarf primaries. RKSTAR's foundation is based on archival data from space-based astrometric surveys, \textit{Hipparcos} and \textit{Gaia} Data Releases 2 (GDR2) and 3 (GDR3). We discuss the construction of the catalog from the selection of primary K dwarfs to the validation of lower mass, gravitationally bound wide companions resolved with astrometry in these data archives. We present results for 1072 stellar and four brown dwarf companions in 987 K dwarf primary systems at projected separations of 0\farcs522--1019\farcs154 that correspond to 20--30000 AU in physical space. We obtain 22.10$\%$$\pm$0.62\% for the stellar multiplicity rate of wide companions to K dwarf stars, with a trend that declines in each decade of separation from 30 AU outward. In this RKSTAR edition, we do not report on results of companions unresolved in \textit{Gaia} and \textit{Hipparcos}, but we do augment the companion list by identifying and flagging 984 single K dwarf primaries with potential unresolved companions using four multiplicity parameters in GDR3. Adding these doubles the stellar multiplicity rate to 44.11$\%$$\pm$0.74\%, where we expect nearly all to be true multiples. We create a mass-luminosity relation with available literature masses spanning K dwarfs to red dwarfs at the hydrogen burning limit and provide luminosity and mass functions for K dwarf stars, both of which exhibit slow increases through the K dwarf regime. 

\end{abstract}


\section{Introduction} \label{sec:intro} 
\setcounter{footnote}{0}

K dwarfs mark an intriguing regime of stars between the smallest stars, the M dwarfs, and the only stellar type known to host a planet with life, the G dwarfs. K dwarfs are sometimes nicknamed ``Goldilocks Stars" and referred to in literature by the phrase ``the K dwarf advantage" based on a compromise between long-term stable, habitable conditions for exoplanets and the detectability of small, terrestrial worlds \citep{2016ApJ...827...79C}, \citep{2022A&A...667A.102L}. They account for 11\% of stars in the solar neighborhood \citep{2024ARA&A..62..593H} and at masses of $\sim$0.6--0.9 $M_{\odot}$, fuse hydrogen into helium stably for tens of billions of years, making them durable locations for habitable exoplanet environments.

Here we present the 2026 edition of the RKSTAR catalog (RECONS\footnote{REsearch Consortium On Nearby Stars, {\it www.recons.org}} K STAR), a volume-limited catalog of K dwarf primary systems within 50 pc of the Sun, defined as systems in which the K dwarf is, and has always been, the most massive star. This edition captures both K dwarf primaries and their wide\footnote{We define ``wide" as every bound companion resolved with astrometry in these surveys.} companions, found through the space-based astrometric surveys \textit{Gaia} and \textit{Hipparcos}, specifically utilizing \textit{Gaia} Data Release 3 \citep{2023A&A...674A...1G} and 2 \citep{GaiaDR2_2016,GaiaDR2_2018b} (hereafter, GDR3 and GDR2), as well as the most recent \textit{Hipparcos} reduction \citep{2007A&A...474..653V}. The primary goals of this paper are to (1) provide a volume-limited, (nearly) volume-complete list of K dwarf primaries within 50 pc, and (2) canvass those primaries for all companions directly detected, or for which there are indicators that a companion is there, in those space missions. The RKSTAR Project consists of four Surveys: Wide Field, Speckle Imaging, Characterization, and Radial Velocity. This paper focuses on the Wide Field Survey and supplies target lists for the remaining three projects that are in progress. Future editions of RKSTAR will contain literature reviews for companions at separations smaller than the resolution limits of \textit{Gaia} and \textit{Hipparcos}, as well as new companions detected in our ongoing Speckle Imaging and Radial Velocity Surveys. Characterization data are also being collected in our systematic reconnaissance of the K dwarfs to determine their fundamental parameters, ages, and activity levels \citep{2026AJ....171..175H}.

One motivation for the creation of RKSTAR is the NASA flagship mission, the Habitable Worlds Observatory (HWO), which has a goal to characterize 25 exoEarths \citep{2021pdaa.book.....N}.  According to the latest HWO target star list (TSS25, \cite{2025PASP..137j4402T}), RKSTAR contains 29 Tier 1 stars, 79 Tier 2 stars, and 4328 Tier 3 stars, leaving only 30 RKSTARs that are not currently being considered for HWO observations. RKSTAR will set the stage for characterizing K dwarf attributes, such as  their stellar and planetary architectures, and pave the way for selecting the ideal stars to search for and directly image Earth-like exoplanets in their liquid water zones.

We continue this paper in $\S$\ref{sec:compare} by describing the motivation for detailed studies of K dwarfs via comparisons to G and M dwarfs --- comparisons to their lower and higher mass counterparts are both revealing and illustrative. We then discuss the steps taken to construct RKSTAR in $\S$\ref{sec:sample}, including the definition of K dwarfs using \textit{Gaia} absolute $G$ magnitude. We first describe the process of gathering K dwarf primaries via results from \textit{Gaia}, using both GDR3 and GDR2, and \textit{Hipparcos}. This is followed in $\S$\ref{sec:sample} with descriptions about K dwarf removals --- because they are not primaries or through special considerations --- resulting in a final list of RKSTAR systems. $\S$\ref{sec:comp} describes the wide companions confirmed in \textit{Gaia} and \textit{Hipparcos}, including details about the selected astrometric constraints for gravitationally bound companions with common proper motions and parallaxes. In $\S$\ref{sec:ind}, we set the stage for discovery of close companions not resolved in \textit{Gaia} and \textit{Hipparcos} by examining four \textit{Gaia} parameters as indicators of hidden multiplicity. Results derived from RKSTAR are presented in $\S$\ref{sec:results}, where we report the best available multiplicity rate for wide companions to K dwarfs to date, a mass-luminosity relation from the most massive K dwarfs down to red dwarfs at the hydrogen burning limit, and reliable luminosity and mass functions for the nearest 4466 K dwarfs presented in this work. Here, we also analyze the wide companions in physical terms by deriving projected separations in AU via parallaxes and focus on the set of (nearly) complete companions spanning 30--30000 AU because many close companions are not resolved in these surveys within 30 AU. These results are discussed and placed in context in $\S$\ref{sec:disc}, which outlines continuing work to vet RKSTAR and to recover additional K dwarf systems, a comparison of RKSTAR systems to those in the \textit{Gaia} Catalogue of Nearby Stars, comparisons of multiplicity rates, luminosity functions, and mass functions, a discussion of moving groups, and a short description of RKSTAR's sister catalog, RMSTAR. Finally, we summarize our findings and their implications from this edition of RKSTAR in $\S$\ref{sec:conc}. Details about a few systems worthy of note are given in Appendix \ref{sec:worthyofnote}, and a Table of the K dwarfs sequestered in a list of non-primaries that are not present in RKSTAR is available in Appendix \ref{sec:removals}.

\section{The Case for K Dwarfs: Comparisons to G and M Dwarfs} \label{sec:compare} 

\subsection{K Dwarfs vs.~G Dwarfs}

G dwarfs account for 6\% of nearby stars \citep{2024ARA&A..62..593H}, and of course our Sun hosts the single example of a planet known to have life. Compared to K dwarfs, their smaller numbers and shorter lifetimes may make suitable environments for life less common overall, and pragmatically it is more difficult to detect Earth-like exoplanets in the liquid water zones of G dwarfs than K dwarfs. For example, an Earth-like exoplanet (1 $R_{\oplus}$) around a G dwarf like the Sun (1 $R_{\odot}$), would dim the starlight by only $0.008\%$ (80 parts per million), and transit dips would only occur only once per year at 1 AU. Such a planet induces a radial velocity semi-amplitude of only 9 $cm/s$ for an orbit seen edge-on, requiring long observing baselines for surveys and copious time on an extreme precision radial velocity instrument. Comparable planets around K dwarfs provide larger transit depths (0.01-0.02\%) and larger radial velocity signals (10--22 $cm/s$) in liquid water zones that correspond to 0.6--1.2 AU and orbital periods of 170-480 days for K0V stars and 0.3--0.6 AU and 60-170 days for K9V stars \citep{2013ApJ...765..131K}. G dwarfs also produce more radial velocity jitter from granulation and surface fluctuations than K dwarfs \citep{2021A&A...649A..16D}, making signal extraction for small planets more difficult. In addition, asteroseismology observations of nearby K dwarfs show that solar-like oscillations can be as small as 2--6 $cm/s$, which is lower than the semi-amplitude of an Earth-like exoplanet in the habitable zone \citep{2024ApJ...975..147H,2024A&A...683L..16C}, whereas G dwarfs suffer from solar-like oscillation amplitudes of $20$ $cm/s$, often masking or mimicking planetary signals.

\subsection{K Dwarfs vs.~M Dwarfs}

M dwarfs are the most common type of star in the solar neighborhood, and presumably the Universe, accounting for 75\% of all stars \citep{2024ARA&A..62..593H}. These small stars have main sequence lifetimes up to hundreds of times longer than the age of the Universe, and are easier to probe for terrestrial exoplanets than G and K dwarfs because of their smaller sizes and masses. They are key targets for exoplanet searches because the potential liquid water zones on orbiting planets are very close to the stars, resulting in fast orbits for transit detections and relatively high reflex motions for a given planet mass during radial velocity searches. 

However, exoplanets around M dwarfs face a number of issues that may not make them ideal for habitability. In their liquid water zones, orbital periods for exoplanets around M dwarfs are measured in days and orbital semimajor axes are only fractions of an AU, typically resulting in tidal locking within the first billion years after planet formation \citep{2017CeMDA.129..509B}, although this may not be as great a problem as sometimes inferred \citep{2007AsBio...7...30T}. Even so, M dwarf flares can reach energies of our Sun ($\sim$$10^{32}$ ergs) on a daily basis \citep{2017ApJ...843...31Y}, perhaps creating particularly challenging environments for worlds in the liquid water zone. For comparison, the Sun reaches this level only about once per solar cycle, and the Earth is at a more distant 1 AU than similarly illuminated M dwarf planets. K dwarfs have less energetic flares than stars like our Sun and less frequent flare rates than M dwarfs \citep{2019A&A...622A.133I}, and K dwarf flare rates appear to decline with age like higher mass stars, while M dwarfs remain at saturated flare activity levels for longer periods of time \citep{2021A&A...645A..42I}.

Because of their low masses, M dwarfs may take up to a billion years to reach the main sequence, thus exposing liquid water zone exoplanets to UV and X-ray radiation for longer periods of time than for more massive stars, driving water photolysis and hydrodynamic escape in early exoplanet atmospheres \citep{2022ApJ...928...12D}. The increased fluxes range from 5--50 times higher for early type M dwarfs to 1000 or more times for late type M dwarfs compared to K dwarfs, due to both intrinsic stellar activity differences and the proximity requirement for planets in habitable zones, potentially making the maintenance of a planetary atmosphere more difficult when orbiting an M dwarf than a K dwarf \citep{2019ApJ...872...17R}.

Still, exoplanets around K dwarfs are not immune to problems. By the time K and M dwarfs both settle onto the main sequence, the NUV incident flux of K dwarfs exceeds that of M dwarfs \citep{2023ApJ...951...44R}, and high levels of NUV radiation may photodissociate atmospheric molecules significant for life. In X-rays, although K dwarfs consistently have incident fluxes typically 3--15 times lower than M dwarfs, K dwarf fluxes decline with age more slowly possibly due to spin-down stalling and slower core-envelope recoupling \citep{2019ApJ...879...49C, 2020ApJ...904..140C}, and by the time both have settled on the main sequence, K and at least early-type M dwarfs have similar incident X-ray fluxes \citep{2023ApJ...951...44R}. Nonetheless, K dwarfs spend $\sim$100 Myr to reach the main sequence, subjecting exoplanets to these environments for shorter periods of time. Additionally, lower integrated X-ray irradiation levels mean that upper atmospheres of exoplanets are heated less, and as a whole may be more likely to survive around K dwarf stars.

Finally, M dwarfs rarely host Jupiter analogs \citep{2023AJ....166...11P} that may play a role in delivering necessary water and other materials for life as we know it. In fact, the absence of giant planets may result in there being no exo-asteroid belts that could provide volatiles to inner planets. While all of these factors do not rule out the possibility of life on exoplanets around M dwarfs \citep{2007AsBio...7...30T}, these challenges imply that habitable environments may be highly constrained for planets around M dwarfs.

\subsection{Points in Favor of K Dwarfs}

Here we summarize key points related to the suitability of K dwarfs as exoplanet hosts relative to G and M dwarfs:

$\bullet$ K dwarf lifetimes are much longer than G dwarfs, typically 15 to 70 billion years \citep{2016ApJ...827...79C}, long enough that none have evolved off the main sequence in the history of the Universe. They may provide long-term sustainable and favorable environments for the development of life. One astrobiology study shows that a type of garden cress grows comparably, and a type of cyanobacteria exhibits significantly higher photosynthetic efficiency and growth under K dwarf radiation compared to solar conditions \citep{2024IJAsB..23...18V}.

$\bullet$ K dwarfs provide easier detections for Earth-like exoplanets than G dwarfs in both transit and radial velocity methods due to closer in habitable zones. Surface fluctuations appear to be less problematic for radial velocity searches compared to both G and M dwarfs \citep{2021A&A...649A..16D, 2024ApJ...975..147H,2024A&A...683L..16C}. 


$\bullet$ K dwarfs are dynamically favored because unlike planets orbiting M dwarfs that tidally lock, K dwarf planets at the distances where liquid water may exist (0.3--1.2 AU) are unlikely to lock \citep{2017CeMDA.129..509B}. 

$\bullet$ K dwarfs {\it do} host Jupiter-analog exoplanets, \citep{2021AJ....162..176P} --- certainly at higher rates than M dwarfs \citep{2008PASP..120..531C,2023AJ....166...11P}, and possibly at similar rates to G dwarfs \citep{2015ApJ...814..130M} --- that may be key to providing water to inner terrestrial planets.

$\bullet$ It has been estimated that the amount of radiation falling upon young exoplanets in the habitable zones of late-G to mid-K dwarfs is the ideal amount to sustain liquid water and an atmosphere \citep{2016ApJ...827...79C}. The K dwarf advantage might exist at X-ray wavelengths, but it does not appear as promising in the UV \citep{2023ApJ...951...44R}. However, exoplanet atmospheres are more likely to survive around K dwarfs than M dwarfs because of lower incident X-ray flux, low to non-existent tidal locking effects, plus lower intensity and shorter duration flare histories for planets in habitable zones \citep{2019A&A...622A.133I, 2021A&A...645A..42I}. Both flare rate frequencies and energies for K dwarfs fall between those of G and M dwarfs, perhaps providing the most tolerable environments to maintain planetary atmospheres. 


Overall, K dwarfs provide a compromise between detectability (closer in liquid water zone exoplanets than G dwarfs) and habitability (appear to have more suitable host star environments than M dwarfs). Historically, exoplanet surveyors have set their sights on solar-like G dwarfs to find worlds in environments similar to our own and on M dwarfs due to the relative ease of terrestrial planet detections. These efforts have left a notable gap in the proportion of K dwarfs surveyed and a consequent dearth of confirmed planet detections. According to the NASA Exoplanet Archive as of 2026 July 01, of the 934 exoplanets reported within 50 pc (and with Default Parameter Set = 1), 375 have been found orbiting G dwarfs and higher mass stars, 247 around K dwarfs, and 309 around M dwarfs. While these numbers overall are relatively similar for the three types of stars, Figure 1 of \cite{2022A&A...667A.102L} showed that for all known exoplanets at the time (no distance cut), there are far more detections of planets in habitable zones for G dwarfs than M dwarfs, and even fewer for K dwarfs, with a particular detection gap for mid to late K dwarfs. For all of these reasons, we recommend more attention be placed on K dwarf stars in the search of habitable worlds, and RKSTAR sets the foundation to do so.

\section{The RKSTAR Catalog} \label{sec:sample}

\subsection{Defining the Sample} \label{sec:kprim}

RKSTAR aims to define for the first time a volume-limited, volume-complete sample of K dwarf stars within 50 parsecs of the Sun. In conjunction with the RMSTAR Catalog \citep{2026arXiv260917729L}, we lay the groundwork for unprecedented statistics on what constitutes the majority of stars that exist in the solar neighborhood, and presumably in the Milky Way and beyond. Here, we describe the steps undertaken to construct this initial edition of RKSTAR.

First, RKSTAR specifically lists systems in which a K dwarf is the primary star in the system. This requirement is in place so that we may better understand the types of companions that can exist around K dwarfs and at what distance regimes they are found. Systems with more massive primaries would shift our focus toward understanding the characteristics of systems with more massive stars rather than K dwarfs. Thus, K dwarfs that are companions to higher mass stars now or that were of higher mass in the past, i.e., white dwarfs, are not built into RKSTAR, but provided as a supplementary list that can be found in Appendix \ref{sec:removals}. 

\begin{figure}[h]%
    \centering
    {{\includegraphics[width=8cm]{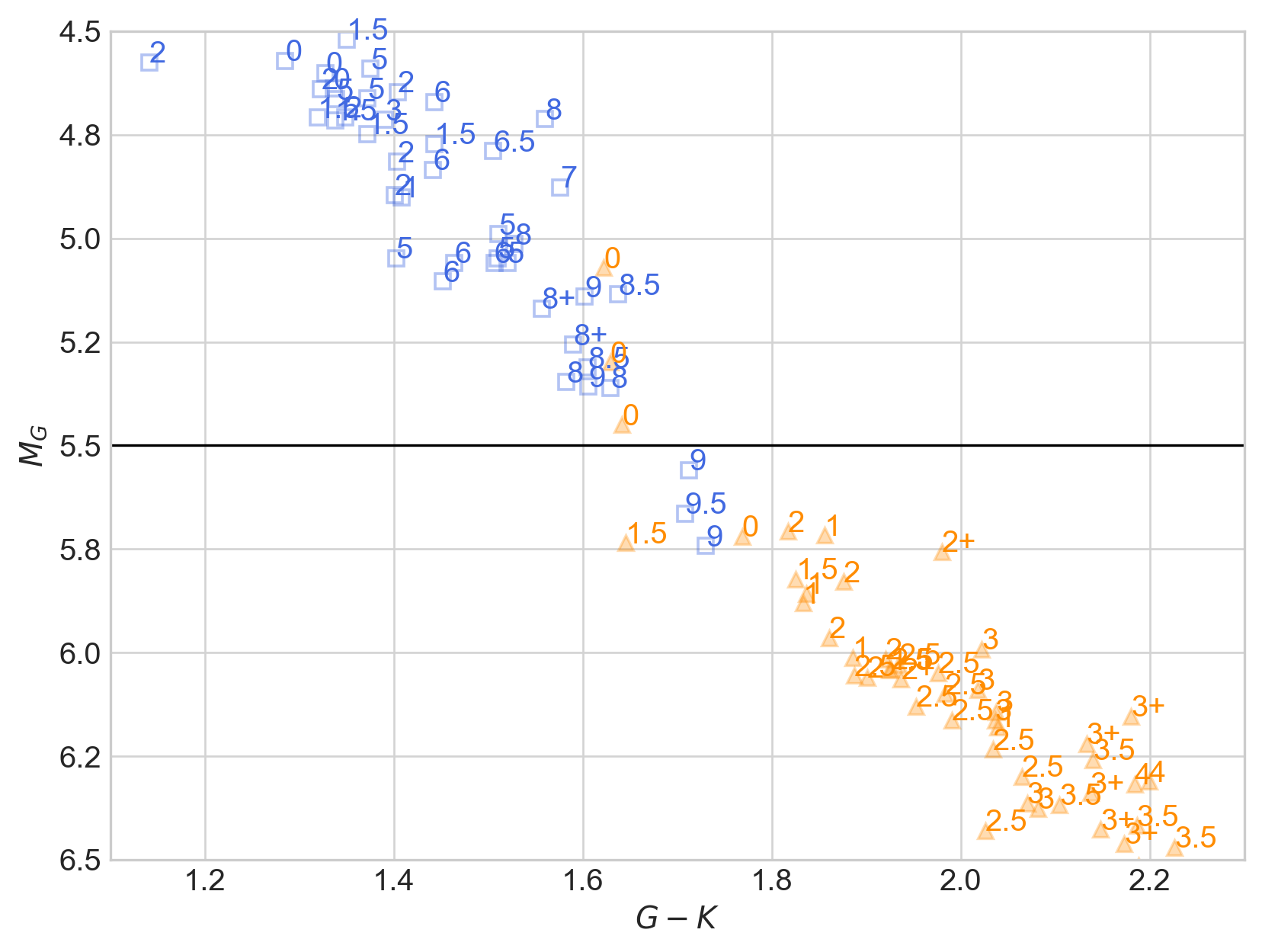} }}%
    \qquad
    {{\includegraphics[width=8cm]{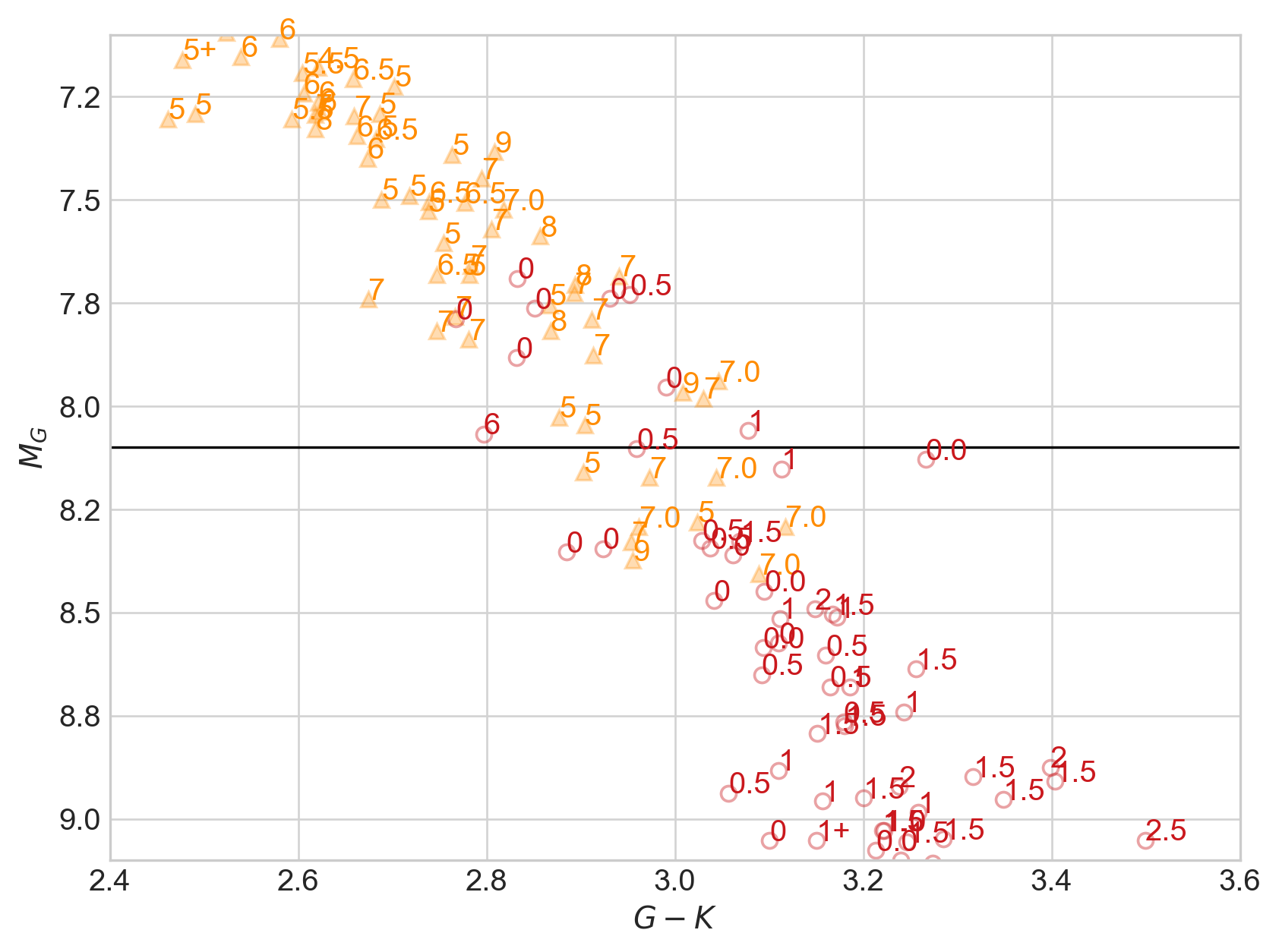} }}%
    \caption{\label{plot:HR} HR diagrams with \textit{Gaia} absolute magnitude, $M_G$ plotted against $G-K_s$ color, where $K_s$ is from 2MASS photometry. Blue represents G dwarfs, orange represents K dwarfs, and red represents M dwarfs, all with spectral classifications from \cite{2003AJ....126.2048G} or \cite{2006AJ....132..161G}, for which the numerical subtypes are labeled to the upper right of each point. The upper panel shows the G/K dwarf border, where 5.5 is our selected cutoff for the brightest main sequence K dwarfs, with three G stars below and three K dwarfs above the line. The lower panel shows the K/M border, where 8.1 is our selected cutoff for the faintest K dwarf, with nine K dwarfs below and nine M dwarfs above the line.
    \scriptsize}
\end{figure}

We define membership in RKSTAR first by requiring that a K dwarf have a parallax of at least 20 mas in GDR3, or for stars that are not in GDR3, have parallaxes of that size in GDR2 or \textit{Hipparcos}. To define both the bright and faint limits for K dwarfs, we use \textit{Gaia's} absolute $G$ magnitude, $M_G$, because of the comprehensive availability of these photometric measurements. Figure \ref{plot:HR} highlights our methodology to define \textit{Gaia} magnitude limits for K dwarf stars with 2MASS $K_s$ magnitudes \citep{2006AJ....131.1163S} and spectroscopic classifications reported in \cite{2003AJ....126.2048G} and \cite{2006AJ....132..161G}. The magnitude limit for a K dwarf star is chosen such that overlapping classifications are balanced. There are three interlopers on opposite sides of the $M_G$ = 5.5 G/K line for the bright limit and nine on either side of the $M_G$ = 8.1 K/M line for the faint limit, which is first described in \citep{2024ARA&A..62..593H}.  Here we define the upper limit for a K dwarf for the first time as $M_G$ = 5.5. Henceforth, we define a main sequence K dwarf star to have $M_G$ = 5.5--8.1.

In Table \ref{tab:params} we list the data sources for the astrometry, photometry, and spectroscopy included in RKSTAR. GDR3 is the fundamental source for most data, supplemented by values from GDR2 or \textit{Hipparcos} when GDR3 does not provide data. We also provide four \textit{Gaia} parameters we use as indicators for hidden multiplicity, discussed further in $\S$\ref{sec:ind}: re-normalized unit weight error -- \texttt{ruwe} -- hereafter ``RUWE", image parameter determination fraction of multiple peaks -- \texttt{ipd\_frac\_multi\_peak} -- hereafter ``IPDfmp", \texttt{radial\_velocity\_error} -- hereafter ``e\_RV", and the Non-Single Star Catalog -- \texttt{non\_single\_star} -- hereafter ``NSS".

\begin{deluxetable*}{ll|ll|ll}
\tablewidth{0pt}
\tablecaption{Observational Data Included in RKSTAR 2026}
\label{tab:params}
\tablehead{\multicolumn{2}{c}{\textbf{Astrometry}} & \multicolumn{2}{c}{\textbf{Photometry}} & \multicolumn{2}{c}{\textbf{Spectroscopy}} \\ \colhead{Column}  & \colhead{Source} & \colhead{Column} & \colhead{Source} & \colhead{Column} & \colhead{Source}}
\startdata
RA J2000.0 & GDR3 & $G$ & GDR3/GDR2 & RV + error& GDR3 \\
Dec J2000.0 & GDR3 & $BP$ & GDR3/GDR2 & NSS status (spec) & GDR3 \\
Parallax $+$ error & GDR3/GDR2/\textit{Hipparcos} & $RP$ & GDR3/GDR2 & & \\
Proper Motion (RA) $+$ error & GDR3/GDR2/\textit{Hipparcos} & IPDfmp & GDR3 &  &  \\
Proper Motion (Dec) $+$ error & GDR3/GDR2/\textit{Hipparcos} & Separation & GDR3  &  & \\
RUWE & GDR3 & Position Angle & GDR3 &  & \\
NSS status (astr) & GDR3 &  Mass & Calculation &  & \\
\hline
\enddata
\tablecomments{List of sources for observational data --- astrometry, photometry, and spectroscopy --- in RKSTAR for K dwarf primaries and their companions. Most data are from GDR3, with supplementary data taken from GDR2 or \textit{Hipparcos} when needed.}
\label{tab:params}
\end{deluxetable*}

\subsection{Gathering Primaries for Catalog Construction} \label{sec:cat}

Ideally, we want a sample of several thousand K dwarfs that can be divided into various subsamples based on masses, temperatures, ages, metallicities, activity levels, etc., that will still have sufficient numbers of members to provide robust statistics that answer compelling science questions, including trends through the K dwarf sequence. We also wish to compare and merge statistics from RKSTAR with the companion RMSTAR 25 pc effort, which has $\sim$3300 M dwarf systems \citep{2026arXiv260917729L}. To select the appropriate horizon, we use the results of \cite{2024ARA&A..62..593H}, who report that 75\% of stars within 10 pc are M dwarfs and 11\% are K dwarfs, a ratio of $\sim$7:1. To amass a comparable number of K dwarfs as M dwarfs in RMSTAR, we therefore explore a volume seven times larger, stretching the horizon from 25 pc to 47.8 pc, which we round to 50 pc for RKSTAR. The desired result is achieved, as we find a comparable number of K dwarf systems within 50 pc as discussed below.

We also provide a note about the defining attribute of an entry in RKSTAR, its parallax. In cases where there are multiple components in a system, individual parallaxes are reported in RKSTAR as one of the three sources for astrometry: GDR3, GDR2, and \textit{Hipparcos}. No transfer of parallaxes from one component to another, nor weighted mean parallaxes are computed.

\subsubsection{Primaries from \textit{Gaia} DR3} \label{sec:GDR3}

GDR3 provides a plethora of data on stars in the Milky Way and with astrometric solutions for over one billion sources, has transformed science investigations in modern astronomy. This rich dataset allows us to create a volume-limited, (nearly) volume-complete sample of K dwarfs for RKSTAR.

GDR3's formal brightness limits span a bit further than $G$$\sim$3.0--20.7, but are highly complete in this range \citep{2016A&A...595A...1G}. K dwarfs with temperatures of 5300--3800 K have corresponding energy peaks near $\sim$550--760 nm, roughly centered in the optical wavelengths of the $G$ band. The faintest K dwarfs at the adopted cutoff of $M_G$ = 8.1 described above corresponds to $G$ = 11.6 at 50 pc, much brighter than the faint limit of \textit{Gaia}, thus RKSTAR does not suffer incompleteness for K dwarf primaries within 50 pc due to magnitude limits.

Our first step in creating the RKSTAR membership list was to extract every source in GDR3 with a parallax of at least 20 mas, yielding 51983 sources. We then applied the $M_G$ = 5.5--8.1 limits for K dwarfs, reducing the candidate list to 4875 stars having both a parallax and a $G$ magnitude. The first caveat is that these requirements will miss K dwarfs that do not have a $G$ value or a parallax. We only find occurrences of the latter case, due to problematic astrometry that does not provide a reliable solution from data acquired in the 34-month baseline used for GDR3. 

\begin{figure*} 
    \includegraphics[scale=0.4]{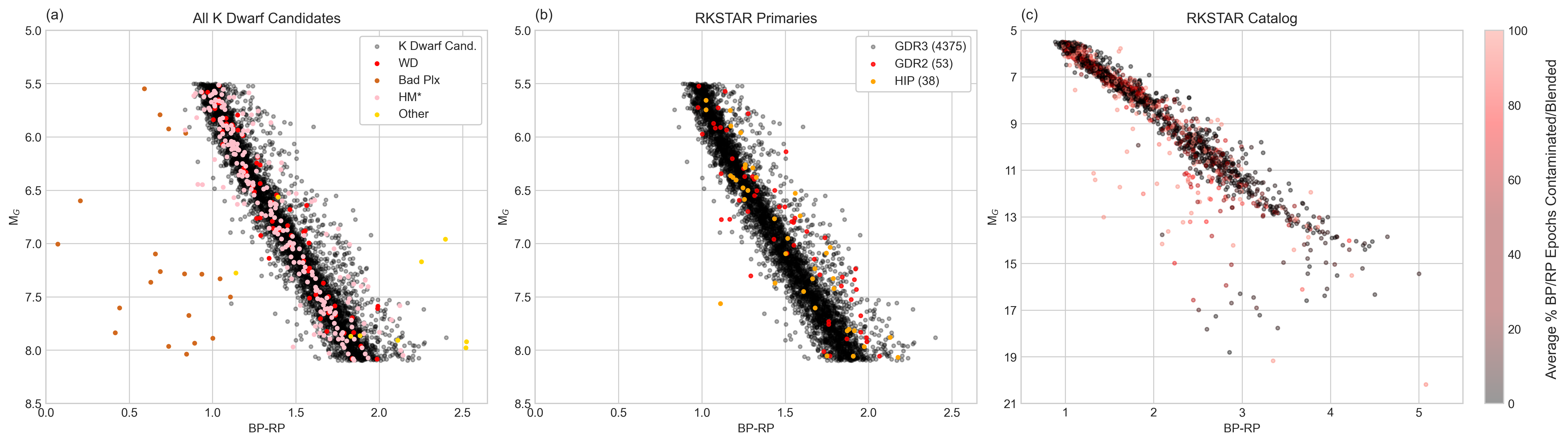}
    \caption{\label{plot:HRd} $M_G$ plotted against $BP-RP$ color for each K dwarf primary and/or their companions resolved by \textit{Gaia} using data from GDR3, GDR2, and \textit{Hipparcos}. (a) shows all K dwarf candidates collected, where gray points are kept in RKSTAR, and other labels are not. Red points are K dwarfs with white dwarf primaries, brown are sources with unreliable parallaxes and colors not representative of a K dwarf at that $M_G$ value, pink are K dwarfs with higher mass primaries ($M_G$ $<$ 5.5), and gold are miscellaneous reasons for removal discussed in $\S$\ref{sec:remoSC}. (b) shows all final K dwarf primaries colored by parallax source, where gray points are GDR3, red are GDR2, and orange are $\textit{Hipparcos}$. (c) shows all K dwarf primaries and their lower mass companions, color-coded by the averaged percentages of $BP$ and $RP$ epochs that are blended or contaminated. The color scale ranges from the most problematic photometry in pink to reliable photometry in gray.
    \scriptsize
    }
\end{figure*}

The resulting RKSTAR candidate primaries extracted from GDR3 are shown in the observational HR diagram of Figure \ref{plot:HRd}(a), along with candidates from GDR2 and \textit{Hipparcos} without parallaxes recovered in GDR3, as described in the next subsections. The distribution of points includes a dense pack of K dwarfs on the main sequence, as well as scattered sources both above and below. The points above are typically binaries or higher order multiples that are unresolved in \textit{Gaia} and appear as single sources (see $\S$\ref{sec:ind}), plus some young K dwarfs in nearby moving groups that have members within 50 pc (see $\S$\ref{sec:KMG}). Below the main sequence are metal-poor subdwarfs and/or halo stars with extreme velocities passing through the solar neighborhood, or in very rare cases, problematic photometry (see RKS1718$-$3459A in Appendix \ref{sec:worthyofnote}). There remain, however, a few categories of K dwarfs that are removed from RKSTAR, colored by the removal reason in Figure \ref{plot:HRd}(a), and discussed further in $\S$\ref{sec:weed}. 

\subsubsection{Primaries from \textit{Gaia} DR2} \label{sec:GDR2}

The first additional dataset we use is the previous \textit{Gaia} data release, GDR2. In our GDR3 trawl, sources without published parallaxes are immediately removed from the RKSTAR candidate list when selecting sources within 50 pc, but some of these have a parallax available in GDR2. In such cases, the reason is that the astrometric position changes of the photocenter fit a single-star model better with the shorter term dataset used for GDR2 (22 months) than for GDR3 (34 months), in addition to certain publication constraint differences between the two data releases \citep{2021A&A...649A...2L}.


We perform a similar search for K dwarfs in GDR2 as discussed in the previous subsection for GDR3. To select a sample, we account for (a) slight shifts in $G$ magnitude measurements between data releases, and (b) change in resolution status between the two releases, e.g., a star is unresolved in GDR2, but resolved in GDR3. Each of the GDR3 candidate K dwarfs are crossmatched to their counterpart entry in GDR2 to determine a maximum shift in $G$ magnitude --- we find the maximum offset to be 0.42 mag for a star unresolved in GDR2, but resolved into two sources in GDR3.  Thus, to capture all potential K dwarfs in GDR2, we extend each end of our adopted $M_G$ range by 0.5, sweeping up candidates with $M_G$ = 5.0--8.6 using only the GDR2 parameters. We include any star in this range with a parallax of at least 20 mas in a draft list of candidates.

To vet this list for entry into RKSTAR, a crossmatch is then performed for each GDR2 candidate against entries in GDR3 and checked by eye, with these resulting possibilities:

$\bullet$ If a source has a GDR3 parallax, the source is either (a) already in RKSTAR or (b) has $M_G$ with the combination of GDR3 $G$ and parallax placing the star outside of $M_G$ = 5.5--8.1. In both cases, the star is removed from the GDR2 candidate list.

$\bullet$ If a source does not have a GDR3 parallax, it is evaluated using the GDR3 $G$ value and the GDR2 parallax. If the combination yields a value for the star of $M_G$ = 5.5--8.1, it is added to RKSTAR; if not, it is discarded.

In the end, we find 82 K dwarf primaries in GDR2 that are missing from GDR3, bringing our total candidate list of K dwarf systems to 4957.

Caveats are warranted for cases in which multiples have separations $<$1\arcsec. For single sources with astrometric solutions in GDR2 that are resolved into two or more sources in GDR3, there are cases where astrometric solutions are not published for either component in GDR3. In such cases, the astrometric solution from GDR2 is assigned only to the source with the brightest $G$ magnitude of the two or more sources without astrometry in GDR3. In cases where the primary already has a parallax in GDR3, but a secondary does not, the joint source parallax from GDR2 is never assigned to the secondary. It is worthwhile to note blending effects may occur for the $G$ measurements and are very likely to occur for $BP$ and $RP$ magnitudes, so photometry may be suspect. 

\subsubsection{Primaries from Hipparcos} \label{sec:HIP}

As a failsafe for recovering K dwarf systems that are not found in GDR2 and GDR3 trawls, we use data from the 2007 reduction \citep{2007A&A...474..653V} of the \textit{Hipparcos} mission \citep{1997ESASP1200.....E} as our final supplemental catalog. \textit{Hipparcos} is more complete at bright magnitudes than \textit{Gaia}, including K dwarfs as bright as RKS0332-0927 (eps Eri) with $H_p$ = 3.865 and $G$ = 3.466. \textit{Hipparcos} results also include a number of stars without astrometric solutions in GDR2 and GDR3 that are likely unresolved binaries or binaries that are split into two sources, but both without parallaxes.

\begin{figure}[h!]
    \includegraphics[scale=0.75]{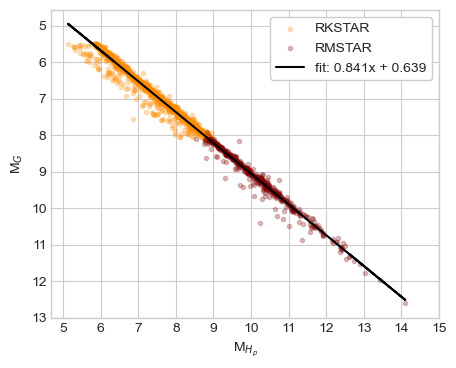}
    \caption{\label{plot:HIPphot} The relation between absolute $G$ magnitudes from \textit{Gaia} and absolute $H_p$ magnitudes from \textit{Hipparcos} is shown, using K dwarf primaries from RKSTAR (orange points) and M dwarf primaries from RMSTAR (red). A best-fit, first-order fit shows the adopted conversion between the two magnitude systems.
    \scriptsize
    }
\end{figure}

Our methodology to recover K dwarfs in the \textit{Hipparcos} dataset is less straightforward than between GDR2 and GDR3 because \textit{Hipparcos} has a different photometric system using $H_p$ magnitudes --- a conversion is needed between $H_p$ and $G$ to identify K dwarfs in the adopted $M_G$ range for which \textit{Hipparcos} parallaxes are used. To this end, we gather primaries in both the RKSTAR and RMSTAR catalogs that have both \textit{Hipparcos} and \textit{Gaia} identifications to create the relation shown in Figure \ref{plot:HIPphot} that relates $M_G$ and $M_{Hp}$. The \textit{Gaia} parallax is used for both absolute magnitude calculations, and the first-order, straight line fit is shown, represented by 

\begin{equation}\label{MG_MH}
    M_G = 0.841 M_{Hp} + 0.639
\end{equation}

\noindent Sources falling below the line are typically unresolved multiples in \textit{Hipparcos} that are resolved into two or more sources in GDR2 and/or GDR3, e.g., with a shift of 0.7 magnitudes brighter in \textit{Hipparcos} for an equal-brightness binary. The few stars that appear above the line have problematic photometry in \textit{Hipparcos} or are variable stars.


An additional example for why \textit{Hipparcos} is needed is illustrative. RKS1718$-$3459 (HD 156384) is a very nearby (6.8 pc from $\pi$ = 146.29 $\pm$ 9.03 mas in \textit{Hipparcos}) system comprised of a close pair of K dwarfs (A and B) and a more distant M dwarf tertiary (C) with several reported planets \citep{2013A&A...549A.109B, 2013A&A...556A.126A}. AB is a single source without a parallax in GDR3 and is completely absent in GDR2. Thus, the \textit{Hipparcos} parallax is adopted. Component C is present in GDR3, GDR2, and \textit{Hipparcos} with its most recent parallax in GDR3, $\pi$ = 138.07 mas, consistent with the primary's \textit{Hipparcos} parallax. 

Next, we gather all \textit{Hipparcos} sources within 50 pc, extract their $Hp$ values and parallaxes, calculate $M_{Hp}$ and convert those values to $M_{G}$ using the relation shown in Figure \ref{plot:HIPphot}. Similar to our GDR2 methodology, to identify RKSTAR candidates we extend $M_G$ by 1.0 mag beyond the bright and faint limits to account for sources that fall off the fit; a full magnitude offset is adopted because of the different photometric systems, conversion required, and errors in \textit{Hipparcos} parallaxes, resulting in a range of converted $M_G$ = 4.5--9.1 for our first draft list. For recovered stars, the GDR3 $G$ magnitude is combined with the \textit{Hipparcos} parallax --- if the result yields $M_G$ = 5.5--8.1 and the star does not have a parallax in GDR2 nor GDR3, it is added as a potential new RKSTAR member. We find 39 additional members, bringing the total number of primary K dwarf candidates in RKSTAR to 4996.

\subsection{Weeding Out K Dwarfs That Are Not Primaries} \label{sec:weed}

RKSTAR includes K dwarf systems in which the primary star is a K dwarf because we are interested in various aspects of systems such as formation, dynamics, and planet presence relevant to stars with masses corresponding to K dwarfs that dominate the systems. Here we outline our methodology to weed out K dwarf stars that are not system primaries --- this includes systems with more massive main sequence stars at higher luminosities and temperatures than K dwarfs, as well as systems with white dwarfs in which the precursor stars were more massive. 

To identify stars that are in a system, the same methodology is used for higher mass main sequence stars and white dwarfs as is applied in our search for lower mass, gravitationally bound companions in $\S$\ref{sec:comp}, where the criteria are discussed in detail. Briefly, companions must match to specified limits in parallaxes and proper motions and be found within projected separations of 30000 AU of the K dwarf. Each candidate primary K dwarf is queued to GDR3, GDR2, and \textit{Hipparcos}, then searched to an angular separation of $30*\pi$ arcseconds (where the parallax $\pi$ is in milliarcseconds), resulting in a projected separation region 30000 AU in radius. This value is chosen empirically, and is supported by previous work: \cite{2021MNRAS.506.2269E} show that chance alignments begin to dominate the genuine binary population at projected separations of 30000 AU in a catalog of one million \textit{Gaia} binaries. We independently find that the population of parallax and common proper motion pairs drops significantly between 20000 and 30000 AU, unless they are in moving groups, or part of resolved or suspected hierarchical triples (see $\S$\ref{sec:ind} for a discussion of indicators for suspected companions).

\subsubsection{Removing K Dwarfs with Higher Mass Primaries}

Among the 4996 candidate K dwarf primaries, 251 are found to be bound to higher mass main sequence stars with $M_G$ $<$ 5.5, including one K dwarf star gravitationally bound to Regulus, where Regulus was too bright to be recovered in GDR2 and GDR3. These more massive components have $M_G$ = $-$0.33--5.49 and spectral types of giants, as well as B-type to late-type G dwarfs on the main sequence.  These K dwarfs are removed from RKSTAR, but are captured in the supplementary list in Appendix \ref{sec:removals}.

Here we note that the constraints in parallaxes and proper motions used to match pairs work most of the time, under the assumption that each component itself is a single star. When in doubt, radial velocities provided by \textit{Gaia} are also used to link components because they typically have errors of a few hundreds of m/s, sufficiently accurate to match most truly bound system components. Nonetheless, there are a few occasions when a brighter star exhibits indications of multiplicity (or is missing entirely from GDR3) and all the available data from GDR3, GDR2, and/or \textit{Hipparcos} are inspected by eye to assess whether or not stars comprise a true system. For example, HD 16760B would be a RKSTAR member because it meets our K dwarf criteria with $M_G$ = 6.439 and a parallax of 20.09 mas. It has similar proper motions to the G2V star HD 16760 with $M_G$ = 4.789 and a parallax of 17.57 mas, which is beyond the RKSTAR horizon. The G dwarf has a RUWE value of 26.546, suggesting that it is an unresolved multiple and that the available parallax is likely incorrect (see $\S$\ref{sec:ind}). The separation is only 14\farcs5, so the stars presumably form a multiple in which the G dwarf is the primary, and the system is not included in RKSTAR. Thus, some flexibility is warranted in building the list of RKSTAR members and their companions.

\subsubsection{Removing K Dwarfs with White Dwarf Primaries}

Among the 4996 candidate K dwarf primaries, 66 are found to be bound to white dwarfs that are fainter (and typically less massive) than the K dwarfs, but were previously A, F, or G dwarf primaries in those systems. Of these, 64 are white dwarfs identified in GDR3 (of which one system has already been removed because it also contains a higher mass star), and two were confirmed via sources other than \textit{Gaia} (see Appendix \ref{sec:removals}).

These white dwarf identifications in GDR3 data were straightforward. White dwarfs have $M_G$ $\sim$ 10--17 and $BP-RP$ $\sim$ $-$0.2--1.9 colors that neatly separate them from the main sequence. We utilize the guidelines outlined in \cite{2021MNRAS.508.3877G} to filter out systems with gravitationally bound white dwarfs. Any objects bound to K dwarf candidates that have $M_G > 6 + 5*(BP-RP)$ are deemed to be white dwarfs and the K dwarfs are removed from RKSTAR.

The two systems with white dwarf primaries found only in the literature are (1) \textit{Gaia} DR3 43789772861265792 (V471 Tau), which is a K dwarf + white dwarf system in a $<$ 1 day orbital period according to the The eXtended Catalogue of Spectroscopic Binary Orbits (SBX) \citep{2026MNRAS.547ag351M}, and (2) \textit{Gaia} DR3 4937000898856156288 (HD 13445), which is a planet-hosting K dwarf with a companion at $\sim$2\farcs6 with no published BP/RP photometry in both data releases. This source was identified by $\textit{Hubble}$ as a white dwarf \citep{2013MNRAS.430..652F}. These sources are captured in Appendix \ref{sec:removals}.

\subsubsection{Removing K Dwarfs via Special Considerations} \label{sec:remoSC}

Here we describe RKSTAR candidate K dwarfs that have been discarded for reasons beyond being bound to a higher mass main sequence star or white dwarf.

{\bf Bad Parallaxes:} A total of 20 potential RKSTAR K dwarfs were removed because of bad parallaxes, typically because the star is in a crowded field. These candidates were found with parallaxes only in GDR2 and appear to satisfy the $M_G$ cutoffs for K dwarfs, but they have at least two of the following issues that are sufficiently suspicious that they are not included in RKSTAR: (1) $BP-RP$ color placing it below and left of the main sequence, (2) $BP-RP$ color bluer than the bluest K dwarf found in GDR3 with $BP-RP$ = 0.83 (see Figure \ref{plot:HRd}(a)), (3) absent from \textit{Hipparcos} or large discrepancies ($>$ 20 mas) in parallax between \textit{Hipparcos} and GDR2, and no parallax in GDR3, (4) parallax errors greater than 1 mas.

{\bf Binary K Dwarfs Near 50 Parsecs:} Another four K dwarf primary candidates have been removed from RKSTAR because these candidates are bound to brighter $M_G$ K dwarfs beyond the 50 pc horizon of RKSTAR, although the candidates themselves are within. Such parallax offsets near the RKSTAR horizon may also be an issue when one or both of the K dwarfs have problematic astrometry --- in these cases, there is not enough information available to conclude their membership status in this edition of RKSTAR.

{\bf Young M Dwarfs:} Five K dwarf primary candidates are removed from RKSTAR because they have been identified to be young M dwarfs. These stars lie well above the main sequence, and in some cases even above the set of unresolved binaries, but have colors similar to that of M dwarfs. Four of these stars are, in fact, T Tauri M dwarfs belonging to TW Hya ($\sim$10 Myr, \cite{2023AJ....165..269L}), at least three of which are likely close multiples due to multiplicity indicators (see $\S$\ref{sec:ind}). The fifth system removed is the well-known M dwarf AU Mic/AT Mic triple system, even though it has $M_G$ = 7.906 --- this system is included in the RMSTAR Catalog. These young M dwarfs have $BP-RP$ = 2.11--2.52 and this range is shared by 28 current RKSTAR members. They are offset from the densest region of the main sequence in Figure \ref{plot:HRd}(a), potentially indicating a future need for a cut in color. There are likely to be more young M dwarfs hidden in RKSTAR, and identifying them is one avenue of future work.

\subsection{RKSTAR 2026 Primaries}

In the HR diagram of Figure \ref{plot:HRd}(b), we show the 4466 K dwarf primaries that form the final membership list of this edition of RKSTAR. Table \ref{tab:numrem} shows a quick summary of the 530 K dwarf candidates that did not make the final membership list. This includes 185 K dwarfs that are in fact secondaries to brighter K dwarfs present in RKSTAR, which are kept in the catalog as companions. Candidates removed from the catalog entirely are tabulated with more information in Appendix \ref{sec:removals}.

\begin{deluxetable}{cc}[h!]  \label{tab:numrem}
\tablewidth{0pt}
\tablecaption{All unique reasons stars were removed from the RKSTAR candidate list and number of removals in each category.}
\tablehead{\colhead{Reason}  & \colhead{\# Removals}}
\startdata
    Higher Mass Primary & 251 \\ 
    White Dwarf Primary &  65 \\ 
    Bad Parallax &  20 \\
    $>$ 50 pc Primary &   4 \\ 
    Young M Dwarf &  5 \\ 
    K Dwarf Secondaries & 185 \\ 
\enddata
\vspace{-0.8cm}
\tablecomments{...}
\end{deluxetable}

We find a range of $G$ = 3.5--11.6 for these RKSTAR primaries, all of which have $G$ magnitudes in GDR3. As described in $\S$\ref{sec:kprim}, we use a combination of GDR3, GDR2, and \textit{Hipparcos} results to build the RKSTAR Catalog of K dwarf systems within 50 pc. Combining results for all three catalogs should yield nearly every K dwarf primary with a parallax and $G$ magnitude out to 50 pc, making RKSTAR effectively volume-complete. We anticipate only incremental changes in the number of RKSTAR systems with the analyses of additional data in \textit{Gaia} Data Release 4 (GDR4).

\begin{figure} 
    \includegraphics[scale=0.64]{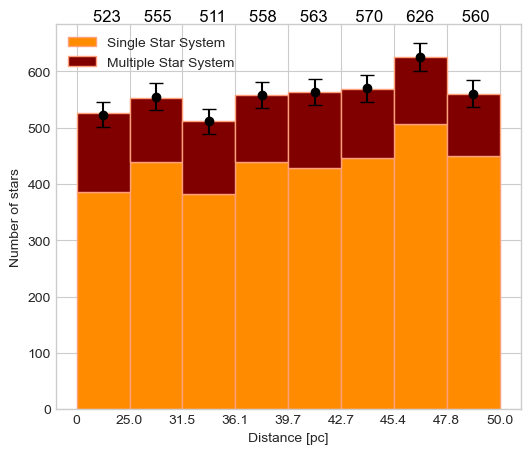}
    \caption{\label{plot:complete} The distribution of K dwarf primaries in RKSTAR in 8 equal volume bins from 0 to 50 pc, colored by single star systems in orange, and systems with at least 1 wide companion found in \textit{Gaia} or \textit{Hipparcos} in dark red. Numbers of K dwarfs in each volume bin are listed at the top of each bin. Errors in black are the square root of the number of stars and each bin, which represent Poisson counting errors. Because roughly equal numbers of systems are found across all bins, the sample is effectively volume-complete throughout the 50 pc volume. 
    \scriptsize}
\end{figure}

In Figure \ref{plot:complete}, we assess the completeness of the sample by comparing the RKSTAR populations in eight equal-volume shells from 0--50 pc. It is evident that there are roughly equal numbers of K dwarf primaries in all eight subsamples, each of which contains more than 500 systems. The uptick in the 45.4 to 47.8 pc volume shell is associated with K dwarfs having similar proper motions, parallaxes, and/or radial velocities that are members of the Hyades cluster.

Table \ref{tab:rksex} provides three example entries of the data with the 32 columns included in the full electronic version of RKSTAR 2026. The column titles are listed vertically underneath ``Column Name". Units are given to the left and a brief description of each column to the right. The first entry, ``char" describes either ``p" for primary, ``g" for \textit{Gaia} companion, or ``h" for \textit{Hipparcos} companion. Each RKSTAR member has a unique name given in the column ``RKS" with the format ``RKS" plus the first four digits each of the epoch 2000 sexagesimal RA and DEC.``num$\_$st" includes the number of stars in the system, not including brown dwarf companions. Most of the remaining columns are self-explanatory; those needing additional details are elucidated when discussed in sections below.

\section{Confirmed Resolved Companions in \textit{Gaia} and \textit{Hipparcos}} \label{sec:comp}

Here we describe confirmed resolved companions to each of our K dwarf primaries. For each K dwarf primary, we perform a by-eye analysis of the nearest sources in GDR3, GDR2, and \textit{Hipparcos} results. If a companion appears in any one or more of these catalogs, the latest available parameters are assigned. All stars and companions with membership in RKSTAR have each separation (column ``sep") and position angle (column ``PA") calculated via GDR3, regardless of if their latest astrometry was obtained via \textit{Gaia} or \textit{Hipparcos}. For all K dwarf primaries in RKSTAR with at least one companion, separations and position angles are calculated relative to the primary ``A", thus the ``map" field will contain how each separation and position angle are calculated. If there is one companion, ``map" will be ``AB", if there are two companions, ``map" will be ``AB" on the brighter of the two companions, then ``AC" on the fainter of the two companions, and so on. ``map" will be blank for single stars and for the primary of a multiple system. These columns are shown in Table \ref{tab:rksex}.

\subsection{Identifying Lower Mass Companions within 30000 AU of the K Dwarfs} \label{sec:lmc}

We search for gravitationally bound companions to the K dwarf primaries in RKSTAR with the same radial search as described in $\S$\ref{sec:weed} to ensure that each star is vetted for companions out to projected separations of 30000 AU. We find a total of 1076 lower mass companions spanning separations of 0\farcs522 to 1019\farcs154.

\input{RKSTAR}

We account for the issue of missing astrometry the same way as we do for primaries --- there will be companions that have missing astrometry in GDR3 that may be available in GDR2 or \textit{Hipparcos}, so we perform a companion search for each K dwarf primary using all three catalogs. As discussed in $\S$\ref{sec:remoSC}, there are cases when components in a multiple have parallaxes straddling the 50 pc cutoff. The rule we follow for companions is that if the primary K dwarf is within 50 pc and its companion is beyond, the system and companion are included in RKSTAR.

\begin{figure*} 
    \centering
    \includegraphics[scale = 0.42]{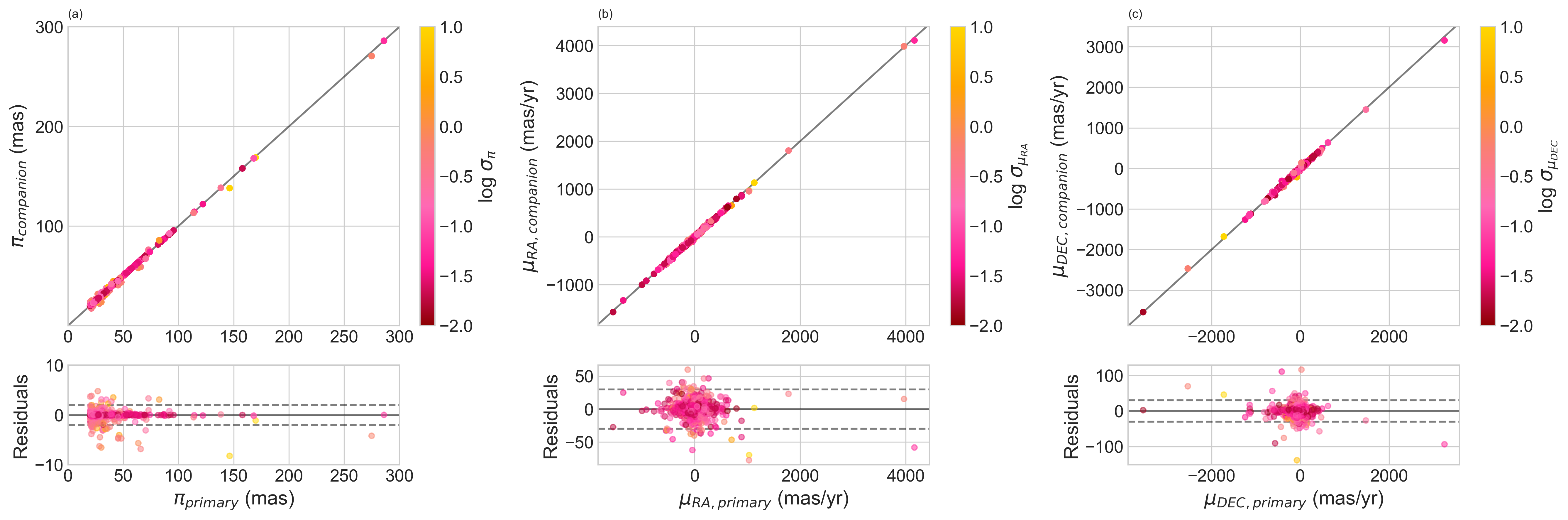}
    \caption{\label{plot:1to1} One-to-one plots of primary versus companion parallaxes and proper motions colored by the log of the reported errors, with residual plots shown as banners below the main plots. Black dotted lines in the residual banners indicate cut-offs of 2 mas for parallax and 30 mas/yr for proper motions before multiplicity indicators are taken into account to evaluate potential hidden companions.}
\end{figure*}

Figure \ref{plot:1to1} shows parallax and proper motion comparisons between the RKSTAR K dwarf primaries and wide companions identified in this work from either GDR3, GDR2, or \textit{Hipparcos}. A typical K dwarf and its companion will have residual differences in parallaxes and proper motions between the dotted black lines in the lower panels that show residuals to the one-to-one lines, if both components are themselves single stars. Points outside these boundaries are pairs in which one or both stars are likely multiples themselves, as often flagged by \textit{Gaia} multiplicity indicators (described in $\S$\ref{sec:ind}). In these cases, we vet pairs as gravitationally bound or chance alignments using what astrometric data are available.

In Figure \ref{plot:HRd}(c), we show all K dwarf primaries (confined to $M_G$ = 5.5--8.1) and their wide, lower mass companions identified in this work. Most of the companions are early to mid-type M dwarfs with $M_G$ = 8.1--14.0. There are very few low mass red dwarf companions with $M_G$ $>$ 14.0, and the dearth is certainly real because {\it Gaia} is sensitive to wide companions as faint as $G$ $\sim$ 20.7, which corresponds to $M_G$ = 17.2 at the 50 pc horizon of RKSTAR. There are large spreads in both $M_G$ and $BP-RP$ color, especially in the companion regime below the main sequence where concerns about genuine bound companions are warranted. Points are color-coded by the averaged percentages of $BP$ and $RP$ photometry epochs for components labeled by \textit{Gaia} as blended or contaminated. A set of companions offset from the main sequence between $M_G$ = 10 and $M_G$ = 16 with $BP-RP$ $<$ 3 is evident, with clean photometry for points in gray and the most corrupted photometry in pink. We determine that the majority of these companions have problematic photometry due to large brightness contrast and proximity to the primary ($\sim$2--5 arcseconds). These points may also be M dwarf + white dwarf binaries, but are not currently revealed as such in this edition of RKSTAR. Finally, the turn toward the blue for companions fainter than $M_G$ = 14 is related to the convolution of late M dwarf spectra with the $BP$ and $RP$ bandpasses, and most of the companions in this region have unblended, uncontaminated photometry even though they are typically faint.

\subsection{Characterizing Wide Companions to K Dwarfs} \label{char}

{\bf Among the 4466 K dwarf systems in RKSTAR 2026, there are 3479 singles, 907 binaries, 75 triples, and 5 quadruples when considering only wide companions. The suite of companions to RKSTAR primaries contains 1076 total companions, comprised of 189 K dwarfs\footnote{Four of these 189 K dwarf companions have parallaxes placing them beyond 50 pc, thus they are not counted in the initial RKSTAR candidate list.}, 879 M dwarfs, four brown dwarfs, and four objects without a published $G$ magnitude but with astrometry that allows us to determine companionship.} Here we are adopting the ranges of $M_G$ = 5.5--8.1 for K dwarfs described in $\S$\ref{sec:kprim} and $M_G$ = 8.1--17.8 for M dwarfs outlined in \cite{2024ARA&A..62..593H}, with red dwarfs extending to spectral type L2.5V \citep{2014AJ....147...94D}, and including the few stellar L dwarfs in the M dwarf comparison.


The four brown dwarf companions RKS0914$+$0426B (2MASS J09153413+0422045), RKS1306$+$2043C (2MASS J13054106+2046394), RKS1320$+$0407B (HD 116012B), RKS2203$-$5647B (eps Ind B) span $G$ = 18.031--20.409, $M_G$ = 17.823--20.193, and angular separations of 66\farcs486--662\farcs586. The faintest in $M_G$ (20.193) and reddest in $BP-RP$ (5.08) companion is, in fact, a binary brown dwarf pair \citep{2004A&A...413.1029M} with spectral types T1 and T6 bound to RKS2203-5647A (eps Ind). RKS0914$+$0426B (2MASS J09153413+0422045) is the faintest in $G$ (20.409) and a binary brown dwarf pair as well, both with spectral types L7 \citep{2006AJ....132..891R}.

The four companions of unknown types are labeled with ``:" next to their component (column ``cmp") identification. These are RKS0121$-$3729B: (no Simbad identification), RKS0306$-$3737B: (CD-38 1024B), RKS0921$+$6024D: (BD+61 1116B), and RKS1944$+$1127B: (G 23-10B). Only the last of these four has a published $BP$ magnitude, giving an $M_{BP}$ of 11.131, likely placing it in the M dwarf regime, but is not classified as such without an available $G$ magnitude. They span angular resolutions of 0$\farcs$756--2\farcs628, separation regimes where companions are prone to issues with photometry and astrometry.

Of the 1076 wide companions, the source of astrometry is GDR3 for 1064, GDR2 for 10, and \textit{Hipparcos} for two. The source of $G$ magnitude is GDR3 for 1064 companions, GDR2 for 8, and four are without a $G$ magnitude in both GDR3 and GDR2 --- these final four were discussed in the previous paragraph. The available set of $G$ photometry is more extensive than for $BP$ and $RP$, as only 909 companions have $BP$ magnitudes in GDR3, 20 in GDR2, and 147 without a published $BP$ magnitude, while 912 companions have $RP$ magnitudes in GDR3, 17 in GDR2, and 147 without a published $RP$ magnitude. Of these, there are 140 without both $BP$ and $RP$. For now, we assume that these are main sequence stars rather than white dwarfs, a set to be addressed carefully in future editions of RKSTAR.

\begin{figure*} 
    \centering
    \includegraphics[scale = 0.49]{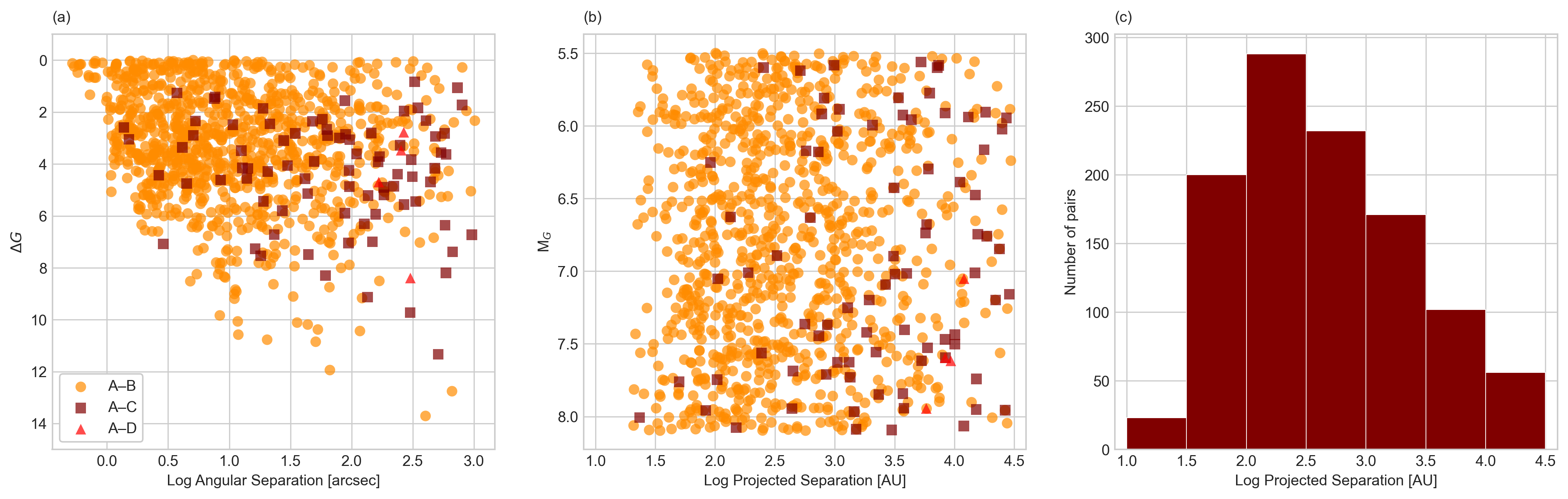}
    \caption{\label{plot:3plot} (a) $\Delta$$G$ magnitude differences vs.~log angular separations in arcseconds between primaries and wide companions in RKSTAR. AB pairs are orange circles, AC pairs are dark red squares, and AD pairs are red triangles. Note the lack of systems with $\Delta$G $>$ 6. (b) $M_G$ of the primaries vs.~log of projected separations in AU for wide companions. Note the small population of companions separated by more than 10000 AU. (c) Histogram of projected separations in AU, showing rising populations at smaller separations from 30000 AU to 100 AU, below which many companions remain to be resolved.}
\end{figure*}

Figure \ref{plot:3plot} includes three panels illustrating key observational characteristics of the RKSTAR wide companions. Figure \ref{plot:3plot}(a) shows the distribution of companions in observational terms, plotting the $G$ magnitude differences vs.~their angular separations for all configurations of binary and higher order systems (AB, AC, and AD). Overall, 910 ($\sim$85\%) companions are found at separations of 1--100$\arcsec$; the dearth of companions below 1$\arcsec$ is not astrophysical, but a consequence of the resolution limit of $\textit{Gaia}$. In total, 951 ($\sim$88\%) of the companions have $\Delta$$G$ $<$ 6, with a smattering of companions that are fainter and detectable at generally large separations.

Figure \ref{plot:3plot}(b) shows how the physical separations of companions in AU relate to the intrinsic brightnesses of the primaries, using $M_G$. There is no significant change in separations with $M_G$, which is a tracer for mass. 

Figure \ref{plot:3plot}(c) is a histogram of the points in (b), showing the distribution of physical separations between primaries and companions. The companion population clearly increases from 30000 AU down to 100 AU, where a false peak is seen --- closer companions are undoubtedly abundant but not captured here given {\it Gaia's} relative insensitivity to resolved companions closer than $\sim$1\arcsec. The increase of companions down to 100 AU, and likely continuing to increase at closer separations, is consistent with previous studies for solar-type dwarfs \citep{2010ApJS..190....1R} and M dwarfs \citep{2019AJ....157..216W, 2024AJ....167..174C, 2025A&A...693A.228C}. Conversely, the decreasing companion rate toward large separations highlights a potential limit for very low mass gravitationally bound companions to K dwarf stars, as has also been found for the M dwarfs in RMSTAR \citep{2026arXiv260917729L}.

In the last bin of Figure \ref{plot:3plot}(c), containing the largest separated binaries, there are 51 total companions, of which 29 are binaries, 21 are triples, and one is a quadruple. The quadruple takes the form of two close stars ($\sim$few arcseconds) widely separated ($\sim$300 arcseconds) by two more close stars ($\sim$few arcseconds). All of the triples are in hierarchical form, with two close stars ($\sim$1--25 arcseconds) and a distant third ($\sim$200--1000 arcseconds). In all but four cases, the primary is attached to the close secondary. Of the 29 binaries, 21 are likely additional hierarchical triple (or higher order) systems based upon the multiplicity indicators described in $\S$\ref{sec:ind}. Of the 8 binaries that do not show indications of being a higher order system, three are in the region of the sky of the Hyades, possibly being a chance alignment or a stable wide binary, and the final five are presumed simple very wide binaries.
These systems either (a) formed via a mechanism allowing a K dwarf star and its companion to remain on a durable, wide orbit, possibly field remnants of dissolved clusters \citep{2010MNRAS.404.1835K, 2011MNRAS.415.1179M}, (b) are hierarchical triples in which three stars formed in the same protomolecular cloud, where two of the three gravitationally decayed to a shorter orbit and kicked out the third to a wider orbit to conserve angular momentum \citep{Weinberg_1987,Binney_2008,Jiang_2010}, or (c) belong to moving groups and are chance alignments rather than truly gravitationally bound systems \citep{2021MNRAS.506.2269E}.

\subsection{Wide Companions Missed} \label{sec:missedcomp}

There are several categories of true wide companions not yet listed in RKSTAR. The first includes objects that have similar parallaxes and proper motions, but which do not reach our match limits used to be confident that components comprise a system. Oftentimes, these likely companions have high RUWE and/or IPDfmp values (see $\S$\ref{sec:ind}) indicating that they are unresolved binaries themselves with corrupted astrometry. An example is illustrative: the primary in the RKS1312$-$2639 (CD-26 9578) system has $\pi$ = 20.6924 mas, an included secondary $\sim$7$\arcsec$ away has $\pi$ = 20.7967 mas, but a potential third component at $\sim$550$\arcsec$ that is likely an unresolved binary with $\pi$ = 15.9777 mas, RUWE = 20.614, and IPDfmp = 64. One direction of the proper motion agrees, but the other is offset by $\sim$50 mas/yr. It is possible that in GDR4, updated astrometry and RV values will bring such cases to values consistent with the primaries, but for now we do not include such cases as confirmed wide companions in this edition of RKSTAR, although we expect many of these will be recovered in GDR4 because the astrometry and validating radial velocities will cover 66 months of observations.

The second category of missing wide companions are those without astrometry in \textit{Gaia} or \textit{Hipparcos}. These include close multiples without astrometric solutions, or companions in crowded sky regions where the astrometry is corrupted. Both types of these wide secondaries may also be revealed in GDR4.

A third category of missing (somewhat) wide companions are those at separations just less than 1\arcsec, represented in Figure \ref{plot:3plot}(a), which shows $\Delta$$G$ values between the primary and companion vs.~the angular separations of the two stars. There are only 19 companions detected with separations $<$1\arcsec; in many cases sources in this region may have $G$ magnitudes but no published parallax for either or both primary and secondary sources, which is a requirement for entry into RKSTAR. In other cases, astrometry is published alone without $G$ magnitudes, and these are published in RKSTAR and flagged in the companion column with a colon (e.g. ``B:"). This is expected, as reported in \cite{2024NewAR..9801694E}, who give a completeness rate for near-equal brightness companions of 50\% at 0$\farcs$5 that drops to 0\% at 0$\farcs$3. While these are not particularly wide companions, all but one of the detected systems have $\Delta$G $<$ 4, showing a second bias --- the classic decrease in high-contrast systems at small separations in multiple star surveys. We note that our by-eye inspection of fields around the RKSTAR primaries revealed numerous potential stellar companions ($G$ $\sim$ 10-16) lacking astrometry because they are within $\sim$1\arcsec~of the bright K dwarf. These are kept on a candidate list for future confirmation, likely using speckle imaging or another high-resolution technique.

Finally, a fourth category of missing wide companions includes the lowest mass red dwarfs with $M_G$ values making them too faint to be seen in the outer limits of the RKSTAR sample. We discuss this further in $\S$\ref{sec:mult} and show there are likely few to zero.

\section{Candidate Unresolved Companions} \label{sec:ind}


Here we highlight four \textit{Gaia} parameters used to indicate that a source may be a hidden binary or multiple in RKSTAR: RUWE, IPDfmp, e\_RV, and NSS. A multiplicity flag with prefix ``f\_" is given in RKSTAR for each, with values assigned as either ``TRUE" for possible multiples or ``FALSE" if the value in GDR3 does not point to any unseen companions. We note that blanks rather than FALSE are used for f\_RUWE or f\_e\_RV flags if no astrometric solution is available in GDR3 or no radial velocities are reported, respectively. All sources are either TRUE or FALSE for f\_IPDfmp and f\_NSS.

In the following sections, we describe each of the four parameters and justify the constraints applied to flag RKSTAR primaries as possible unresolved multiples, which often result in higher-than-anticipated errors in astrometry and photometry. Evaluations of these parameters provided insight used to assign the match limits adopted for wide multiples described in $\S$\ref{sec:weed}, and guided our by-eye analysis of systems for which the match limits were relaxed. 

\begin{figure*}[ht] 
\centering
\includegraphics[scale=0.485]{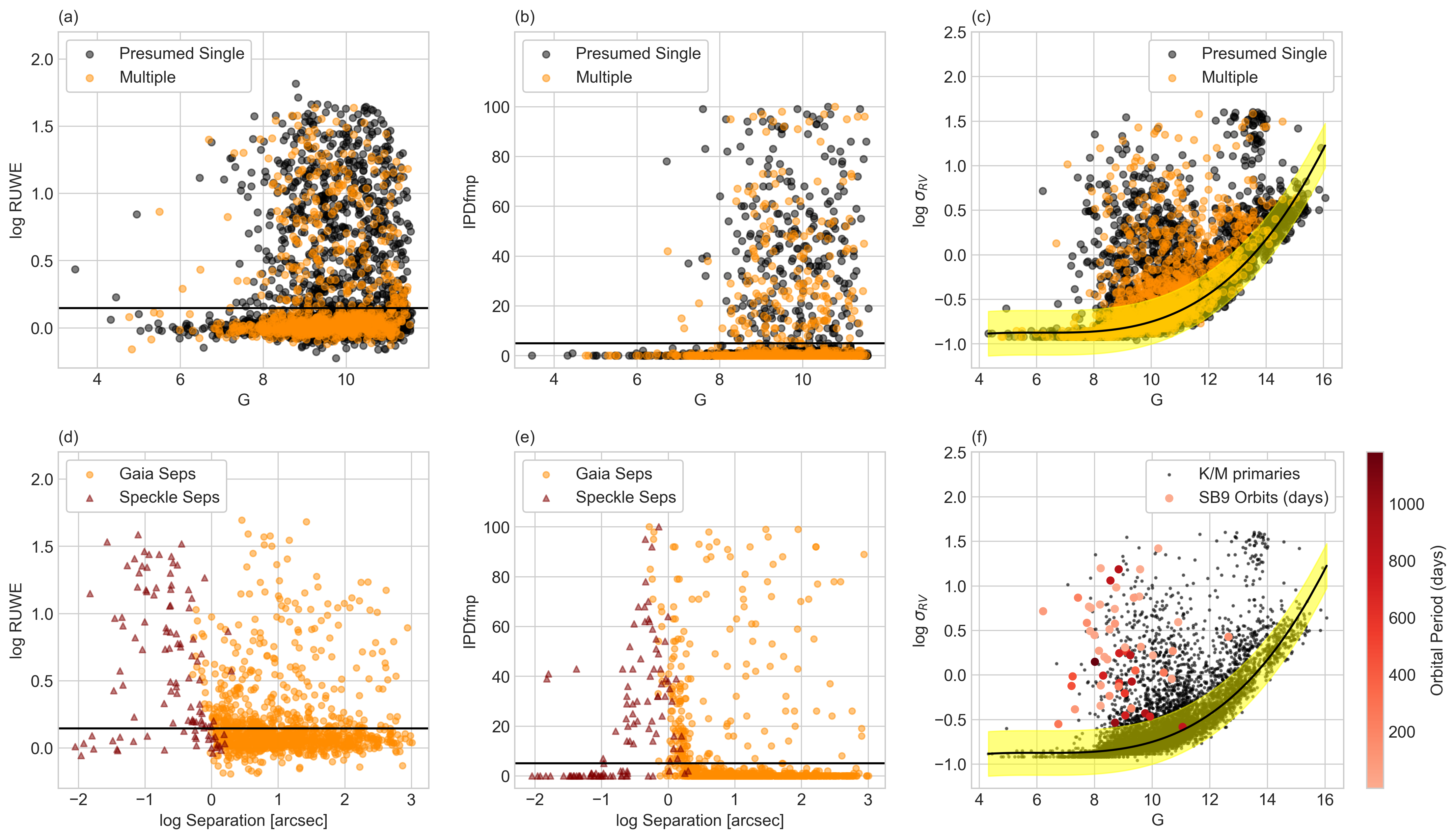}
\caption{\label{6panel} Shown are plots used to flag unresolved multiples in RKSTAR via \textit{Gaia} parameters. In each case, see the text in $\S\ref{sec:ind}$ for cutoff rationales.
(a) shows log RUWE vs.~$G$ magnitude for single and resolved multiple systems in RKSTAR. A horizontal line is drawn at RUWE = 1.4, our adopted baseline above which a primary is flagged as a likely multiple.
(b) shows IPDfmp vs.~$G$ magnitude for single and resolved multiple systems in RKSTAR. A horizontal line is drawn at IPDfmp = 5, our adopted baseline above which a primary is flagged as a likely multiple.
(c) shows log RV error vs.~$G$ magnitude for all primaries in RKSTAR and RMSTAR, colored by single and multiple systems. A third-degree polynomial fit (Equation \ref{eq:RVerror}) is shown in black with a $\pm0.25$ log $\sigma$$_{RV}$ envelope in yellow around the best fit line.
(d) shows log RUWE vs.~log angular separation for binaries and multiples in RKSTAR --- orange points represent wide binaries in GDR3 and dark red triangles are from an ongoing RKSTAR Speckle Imaging Survey. A horizontal line is drawn at RUWE = 1.4. 
(e) shows IPDfmp vs.~log angular separation, using the same point coding as in panel (d). A horizontal line is drawn at IPDfmp = 5.
(f) shows log RV error vs.~$G$ magnitude for all RKSTAR and RMSTAR primaries. Large colored points represent systems reported in SBX with orbital periods in days coded using the color scale on the right. The black line and yellow envelope are the same as in panel (c).
\scriptsize
}
\end{figure*}

We complement the RUWE and IPDfmp plots in Figure \ref{6panel} with data from our ongoing RKSTAR Speckle Imaging Survey \citep{2026AAS...24721108H} that reveals companions unresolved by \textit{Gaia}. In addition, we use SBX \citep{2026MNRAS.547ag351M} to highlight the regime where e\_RV can highlight the presence of an unseen companion.

Overall, this multiplicity assessment of RKSTAR enables surveyors to target and confirm unseen binaries in the sample, as well as revise observing lists for searches using higher precision instruments to reveal exoplanets around single stars. 

\subsection{\textit{Gaia} RUWE}

The Renormalized Unit Weight Error, RUWE, is a reduced $\chi^{2}$ goodness of fit statistic for the astrometric solution of a source. Sources with RUWE $\sim$1 are typically well-behaved solutions, meaning the data fit a single-star model within expected noise and uncertainty levels at a given magnitude. Sources with RUWE $\geq$ 1.4 are not well-behaved \citep{2021A&A...649A...2L}, i.e., the data do not fit a single-star model very well, typically because of an orbiting unseen companion. RUWE is calculated for the photocenter of a source, so if the photocenter wobbles due to an unresolved companion, RUWE will increase. In the case of two equal mass companions, the photocenter will not shift and RUWE will not be affected. 

Figure \ref{6panel}(a) shows log RUWE values versus $G$ for each RKSTAR K dwarf primary. The distribution is heavily concentrated below the black line drawn at RUWE = 1.4 --- above this threshold we consider black points to be likely unresolved multiples.

We find a total of 950 K dwarf primaries in RKSTAR with RUWE $\geq$ 1.4, of which 707 do not have any wide companions. The remaining 243 are either close enough to be resolved and have high RUWE, or are triples with a resolved wide component that provides the separation shown, plus an unresolved companion close to the primary. The complementary plot in Figure \ref{6panel}(d), expands upon panel (a) by plotting RUWE versus log angular separation for all primary K dwarfs with wide companions found in this effort compared to binaries detected in our ongoing RKSTAR Speckle Imaging Survey. The RUWE threshold captures many, but not all, hidden binaries at separations less than $\sim$1\arcsec~because there are many above the threshold and a more modest number below. Thus, there is a need for more than just RUWE to find all unresolved multiples. As in panel (a), most wide binaries are separated sufficiently that RUWE is unaffected, hence the large concentration shown below the threshold. Stars considered multiples above the threshold near 1\arcsec~are either (1) primaries with resolved companions sufficiently close to affect the astrometry of the primary, or (2) hierarchical triples in which the separation shown is for the wide component and the primary likely has a third, unresolved companion. GDR3's data collection timescale of 34 months means that the highest RUWE values should be the result of companions with orbital periods close to or longer than the dataset, but not so long that the orbital motion is absorbed into the proper motion of the system. For reference to Figure \ref{6panel}(d), a K dwarf/M dwarf pair with total mass of 1.2 $M_\odot$ with an orbital period of 10 years would have a semimajor axis of 4.9 AU, or 0\farcs1 at 50 pc and 0\farcs2 at 25 pc, both smaller than \textit{Gaia's} resolution limit. This is, of course, only one example of the many configurations in which K dwarfs have companions, and the RUWE threshold will have different levels of effectiveness for pinpointing unresolved systems at various orbital periods, inclinations, eccentricities, etc.

\subsection{\textit{Gaia} IPDfmp} \label{sec:ipd}

The Image Parameter Determination: fraction of multiple peaks, IPDfmp, is the percentage of image windows secured during \textit{Gaia's} scans that contain multiple flux peaks. \textit{Gaia} itself spins every 6 hours and precesses every 63 days over the course of the mission, increasing the likelihood of detecting multiple peaks on unresolved binaries by sampling position angle space nearly uniformly for a given source \citep{2023A&A...674A..25H}. Sources in \textit{Gaia} are sampled on the AF (astrometric field) window, which is broken into along-scan (59 mas/pixel) and across-scan (177 mas/pixel) directions. For sources brighter than G$\sim$13 (includes all K dwarf primaries in RKSTAR), each window is 12 pixels in AL by 18 pixels in AC, meaning IPDfmp can detect double peaks for binaries with separations up to 2\farcs1 \citep{2016A&A...595A...3F}. For resolved systems around this separation, \textit{Gaia} will generally assign a single window for each source, but in some scan directions, flux from the secondary can be picked up and seen as a blended or elongated double peak in the IPD framework. This is also a function of brightness contrast, making this more sensitive for sources of similar brightness. Thus, IPDfmp may be greater than 0 for resolved binaries even without a third component in the mix. IPDfmp also depends on the angular size of an image, meaning that brighter sources with larger PSFs result in lower chances of double peak detections at smaller separations.

Figure \ref{6panel}(b) shows IPDfmp values versus the $G$ magnitudes for all K dwarf primaries in RKSTAR. A horizontal black line at IPDfmp = 5 is selected as the threshold above which we consider the source a likely multiple. In total, there are 438 K dwarf primaries above our IPDfmp threshold, of which 173 have confirmed wide companions in this effort making them potential new triple or higher order systems, and 265 with no wide companions may, in fact, be unresolved multiples.

In Figure \ref{6panel}(e), we compare IPDfmp and the angular separation of the wide companions resolved in this effort to binaries resolved through the ongoing RKSTAR Speckle Imaging Survey. The range of separations between 0\farcs1--2\farcs1 forming a tall triangle of points is the primary region of interest, showcasing the sensitivity regime of this parameter. \textit{Gaia} has resolved most systems with separations of 1\farcs0--2\farcs1, but a lot fewer from 0\farcs1--1\farcs0. In RKSTAR, the smallest angular separation system found by \textit{Gaia} is 0$\farcs$522, and all systems represented in this plot at smaller separations have been resolved only with speckle imaging. For systems with separations larger than 2\farcs1, most K dwarf primaries fall below IPDfmp = 5; these systems are already resolved higher order systems, simple wide binaries, or configurations not sensitive to IPDfmp. The smattering of orange points with IPDfmp $\sim$ 5 beyond 2\farcs1 represent K dwarf primaries with at least one wide companion in which the primary likely has a close companion as well, making them hierarchical triple or higher order systems. The three stars having IPDfmp $\sim$ 40 with separations less than 0\farcs1 are confirmed or likely close triples revealed with speckle imaging. Two have been found to contain close companions at separations of $\sim$40 mas and $\sim$0\farcs4 confirmed via the literature or RV follow-up, and the third is a system with a companion at $\sim$1\arcsec with a large magnitude difference (not detected by \textit{Gaia}) and a much closer candidate third component. 

Overall, IPDfmp plays a significant role for multiplicity by flagging binaries in between the separation regime of the RUWE parameter and what is actually resolved in \textit{Gaia}. Selecting stars with this limit does not capture very close binaries, nor every possible angular separation due to limitations of the \textit{Gaia} instrument, scan directions, or magnitude differences, but together with RUWE and RV error, most unresolved binaries should be flagged.


\subsection{\textit{Gaia} Radial Velocity Error} \label{sec:erv}

Errors in the RVs measured by \textit{Gaia}, e\_RV, are also useful indicators of multiplicity, because variance in RV measurements may be caused by an orbiting companion that results in higher errors when median values are derived. Primaries from GDR2 and \textit{Hipparcos} benefit from f\_e\_RV, because no astrometric solution is available in GDR3, thus there is no RUWE. RVs are produced by \textit{Gaia} in the 845--872 nm wavelength regime using the Radial Velocity Spectrometer (RVS) instrument that provides a spectral resolution of R$\sim$11500. The RV uncertainties for the majority of RKSTAR primaries with no multiplicity flags range from 110--200 m/s, depending on the brightness of the K dwarf, but the faintest K dwarf primaries of the sample ($G$ $\sim$ 11.5) can reach down to $\sim$400 m/s. 


The GDR3 RV pipeline first processes calibrated spectra per source and per transit for epoch RVs in the ``Single transit analysis" portion of the pipeline. If a double-lined system is detected, RVs are calculated for each component and are shifted to the NSS catalog for orbital parameter derivations --- NSS is the final multiplicity indicator we discuss; see the next section. If the spectra are single-lined, one of two methods are used to calculate a single RV value.

The second portion of the pipeline, the ``Multiple transit analysis", calculates what is given as the published RV for a single \textit{Gaia} source. This is split into two different groups --- sources with $G_{RVS}$ brighter than 12 that includes all RKSTAR primaries, and stars with $G_{RVS}$ fainter than 12, where the break corresponds to $G$$\sim$13. For sources with $G_{RVS}$ brighter than 12, the median and error for the epoch RVs is reported. Sources with $G_{RVS}$ fainter than 12 ($G$$\sim$13) use a different method for error assignment \citep{2023A&A...674A...5K} that produces the dramatic increase of the baseline RV errors for the presumed single stars seen in Figure \ref{6panel}(c) and (f). For all K dwarf primaries in RKSTAR ($G$$\leq$11.6), the error is simply the standard deviation of the epoch RVs.

In Figure \ref{6panel}(c), we plot log of e\_RV versus $G$ for all primaries in the RKSTAR and the RMSTAR catalogs. We recursively fit a third-order polynomial through the range of $G$ magnitudes, using three iterations of 50$\sigma$ sigma-clipping (1$\sigma$ was very small because of the large number of data points), and remove outliers to better fit the baseline distribution of e\_RV, presumably representative of purely single stars. The resulting fit is the black curve described by:

\begin{equation}\label{eq:RVerror}
\begin{split}
    log( \sigma_{RV}) = 0.00214 \cdot G^3 - 0.03920 \cdot G^2 \\
    + 0.23857 \cdot G - 1.35753
    \end{split}
\end{equation}

To make certain that the highest density of points, which are presumably single stars, are not being flagged for multiplicity we add log($\sigma_{RV}$) = $+$0.25 km/s to the fit to create the yellow envelope shown in Figure \ref{6panel}(c).

GDR3 provides RV measurements for 4106 of the 4466 K dwarf primaries in RKSTAR. Of these, we flag 728 K dwarfs above the fitted line + 0.25 km/s in Figure \ref{6panel}(c) potential multiples. Of these, 530 do not have any known wide companions. 

To evaluate whether or not the described region of possible close binaries is realistic, in Figure \ref{6panel}(f), we replot all the primaries in RKSTAR and RMSTAR along with a set of binaries with orbits reported in SBX \citep{2026MNRAS.547ag351M}. We chose to filter out orbital periods less than 1200 days to show the sensitivity of this parameter to the time data was collected in GDR3. As expected, there is a trend of shorter periods resulting in higher e\_RV in \textit{Gaia} because of the larger reflex motions caused by closer companions. The outlined region is generally consistent with where the known binaries fall through the range $G$ = 6--11, with only one RMSTAR of 53 points from both catalogs deep within the yellow envelope. The single point at $G$ = 12.6 is an M dwarf from RMSTAR and is well past the faintest K dwarfs with $G$$\sim$11.5 in RKSTAR. We conclude that the defined region of stars flagged for potential multiplicity is supported by the check of published orbits. 

However, there are a few issues with using e\_RV as a multiplicity indicator. Reported errors can be misleadingly small or large if there are few RV observations, e.g., 26 K dwarf primaries in RKSTAR have only two observations. Small numbers of RV observations can cause (1) values that do not differ if the orbital phases of an RV curve are poorly sampled, resulting in small errors for K dwarfs (100-200 m/s), so true binaries are missed by f\_e\_RV, or (2) values that have inflated errors because of a small number of low-quality observations that result in f\_e\_RV set to TRUE when the star is actually single. Another issue is that active or fast-rotating stars may have inflated e\_RV because their broad lines are difficult to fit accurately, resulting in inconsistent RV values even if no companion is present.


Finally, there are 360 K dwarf primaries without RV measurements in GDR3. Most are flagged with f\_RUWE, f\_IPDfmp, and/or f\_NSS and are likely binaries for which epochal RVs in GDR4 will be revealing. However, 104 stars without RVs and errors are not flagged by any other indicator for one or more of several reasons, including (1) the star is in a crowded field, so spectra are too blended and thus rejected, (2) the star may be very nearby, too bright, and not a binary, e.g., RKS0332$-$0927 (eps Eri) with $G$ = 3.466 does not have published RVs in GDR3, (3) the K dwarf is a close double-lined spectroscopic binary with no solution yet available, and in a configuration that RUWE and IPDfmp do not flag, (4) the star is a fast rotator with lines too wide for accurate RVs. Because it remains unclear which of these is the primary cause for a lack of RV, we do not flag stars without RVs. Such stars may in fact be close binaries, but these are of course prime targets for follow up RV observations.

\subsection{\textit{Gaia} Non-Single Star Catalog}

The final source checked here for RKSTAR multiplicity is the list of stars having solutions in NSS. From astrometric data, NSS gives seven or nine-parameter acceleration solutions due to unresolved companions for various orbital configurations, and reported linear or quadratic trends. The list also includes potential multiples from spectroscopic data, including orbital solutions for single-lined (SB1) or double-lined (SB2) spectroscopic binaries. 

In RKSTAR, we provide the flag f\_NSS next to our other three multiplicity flags, labeled as TRUE if the K dwarf is present in the NSS with accelerations or orbital solutions and FALSE if it not. We also include the NSS value in a separate column as published on VizieR with values of 0 indicating no solution given, i.e., not flagged as a multiple, 1 meaning at least one astrometric solution, 2 meaning at least one spectroscopic solution, and 3 meaning some combination of an astrometric/spectroscopic solution.

Stars selected for inclusion in NSS go through multiple cuts of RUWE, IPDfmp, and more to prioritize accurate parameterizations of binaries, and while it is not a complete sample \citep{2023A&A...674A..34G}, it is useful to add to the mix of other parameters used to indicate multiplicity. For example, f\_NSS picks up 10 RKSTARs unflagged for any other parameter. These may be SB2s that are not flagged by f\_RUWE because a binary with (nearly) equal masses exhibits minimal or no photocenter shift, f\_IPDfmp will be FALSE for SB2s with IPDfmp less than $\sim$0$\farcs$1 (see Figure \ref{6panel}(e)), and such systems often do not have any RV values given in GDR3.

It is important to mention that there are false-positives in the NSS catalog as well. A few examples are illustrative. One is RKS1332$+$7500 (BD+75 510), which is flagged only by f\_NSS as a super-jupiter in a 300 day orbit that is moderately eccentric ($e$$\sim$0.5) and nearly edge-on. However, follow-up RV measurements with the HARPS spectrograph show the reported semi-amplitude, eccentricity, and inclination are incorrect. The semi-amplitude is off by a factor of 15 and the planet is actually orbiting nearly face-on in a highly eccentric ($>$ 0.9) orbit \citep{2023A&A...677L..15S}. We find in our ongoing RKSTAR Radial Velocity Survey that most NSS orbits are fairly accurate, but we now know that RKS1819$-$2119 (HD 168118) has an orbit with incorrect orbital parameters in NSS due to drift from an additional unresolved companion. We believe that orbits in NSS should be considered preliminary until confirmed by independent observations and/or via the more extensive \textit{Gaia} coverage forthcoming in GDR4.

\subsection{Summary of \textit{Gaia} Indicators}

In Table \ref{tab:stars}, we show a matrix for the five examples of RKSTAR primaries with flags indicating they are likely multiples. At the bottom of the table, we list the total flags among the 4466 primaries for each of the four parameters. There is significant overlap --- oftentimes more than one flag is present for a star. The end result is that there are 984 K dwarfs that are not included in the list of 987 K dwarfs with wide companions that are likely to have companions based on the four investigated \textit{Gaia} parameters. These flags should serve as alerts for companions --- most, but not all are likely binaries --- and all should be confirmed with additional data. We have begun a full literature search for known binaries, and our ongoing Speckle Imaging and Radial Velocity Surveys are exploring the parameters spaces of RUWE, IPDfmp, and RV error to map the sensitivities of each parameter for hidden multiplicity.

\begin{deluxetable}{lcccc}[h]\label{tab:stars}
\tablewidth{0pt}
\tablecaption{Examples of Gaia Multiplicity Flags} \label{tab:example}
\tablehead{\colhead{RKS Name}  & \colhead{\texttt{f\_RUWE}} & \colhead{\texttt{f\_IPDfmp}} & \colhead{\texttt{f\_e\_RV}} & \colhead{\texttt{f\_NSS}}}
\startdata
RKS0000$-$1929&  TRUE & FALSE& TRUE & TRUE \\
RKS0000$+$1659&  TRUE & TRUE & TRUE & FALSE\\ 
RKS0011$+$0512&  TRUE & FALSE& FALSE& FALSE\\ 
RKS0011$-$3913&  FALSE& TRUE & FALSE& FALSE\\ 
RKS0028$-$1613&  FALSE& FALSE& FALSE& TRUE \\
\hline
Total TRUE & 950 & 438 & 738 & 367 \\
\enddata
\tablecomments{Totals for each flag are given in ``Total TRUE". Overall, 1882 unique primaries have at least one of these flags as TRUE, of which, 984 do not have any wide companions in this effort.}
\end{deluxetable}

All four parameters checked for identifying likely multiples have different sensitivities for different angular separations or orbital periods, but complement each other nicely in our efforts to mark where the binaries likely are. RUWE values of 1.4 or more flag stars with astrometric perturbations due to unseen companions at separations typically just less than 1\arcsec~given the $\sim$1000 day coverage of GDR3, regardless of the magnitude difference, although it is not sensitive to identical components. IPDfmp values of 5 or more are key indicators of stellar companions with separations of 0\farcs1--2\farcs1, as long as the magnitude difference is not large. e\_RV is larger in value and better suited for shorter orbital periods, including ones missed by RUWE and IPDfmp, and in fact, generally increase as the orbital period of a companion decreases. The presence of double lines in RVS spectra may be one reason RV and e\_RV can be absent in GDR3, possibly pointing to hidden companions, however we do not include this in our multiplicity analysis. Most importantly, these multiplicity parameters work throughout the entire range of $G$ magnitudes for RKSTAR primaries.

\begin{deluxetable}{lccccccc}[h]\label{tab:dr2hip}
\tablecaption{Gaia Multiplicity Flags for Primary and Companion Stars Without Astrometry in DR3}
\tablehead{\colhead{} &
\colhead{\# Stars}  &\colhead{\texttt{f\_RUWE}} & \colhead{\texttt{f\_IPDfmp}} & \colhead{\texttt{f\_e\_RV}} &
\colhead{\texttt{f\_NSS}} &
\colhead{\texttt{not flagged}}
}
\startdata
HIP & 40 & --- & 38 & 2 & 0 & 1 \\
DR2 & 63 & --- & 28 & 45 & 0 & 1
\enddata
\end{deluxetable}
Table \ref{tab:dr2hip} reviews 103 primaries and companions in RKSTAR missing astrometry in GDR3. In all but two cases, they have at least one multiplicity flag indicating a close companion. The two cases without any flags are illustrative into why our multiplicity flag analysis may not contain all of the potential binaries, but are certain to capture the majority.

The one star with only \textit{Hipparcos} astrometry available and no multiplicity flags from our analysis below is RKS1457$-$2124B (HD 131976), an early M dwarf companion that is a double-lined binary on a $\sim$300 day orbit \citep{1999A&A...351..619F}. The one star with only GDR2 astrometry available and no multiplicity flags is RKS1248$-$1543 (HD 111312), a K dwarf primary star with no elevated f\_IPDfmp, nor any published RV or error in GDR3, but with a reported orbit in \cite{2023A&A...674A.114B}. In all cases, it appears stars are missing astrometry due to unresolved multiples at different configurations these multiplicity parameters are sensitive to.

\section{Results} \label{sec:results}

\subsection{Key Attributes of the Nearby K Dwarf Population}

The multiplicity rate (MR), luminosity function (LF), mass-luminosity relationship (MLR), and mass function (MF) for K dwarfs derived in the next three sections are drawn from RKSTAR, the nearly complete list of stellar systems with K dwarf primaries. Although there are undoubtedly some K dwarf companions not yet included in RKSTAR, the derived LF and MF are good first benchmarks for K dwarfs in stellar populations throughout the Milky Way and other galaxies. Because K dwarfs are slightly less massive than G dwarfs and thereby have many similar characteristics, the results given in the next three sections are of particular interest for researchers studying solar-type stars.

\subsection{Multiplicity Rate for Wide Companions} \label{sec:mult}


The multiplicity rate (MR) for wide stellar companions in RKSTAR is 22.10$\pm$0.62\%\footnote{All errors given in this discussion represent binomial distribution statistical errors.}, based upon the 987 unique K dwarf primaries with at least one resolved companion in \textit{Gaia} out of the 4466 total K dwarf systems. These companions span physical separations of 20--30000 AU. This is just over half of the MR of 41$\pm$3\% for solar-type dwarfs with types G2--K3 reported by \cite{2010ApJS..190....1R}, further discussed in $\S$\ref{MRcomp}. Many additional companions lie at separations closer than the resolution limits of \textit{Gaia}, and in $\S$\ref{sec:ind}, we evaluate four additional \textit{Gaia} parameters to flag stars that may harbor these hidden companions. 

We find a total of 984 K dwarfs with no wide companions and having at least one of these indicators flagged as TRUE. Assuming these are all genuine stellar companions, this would bring the total number of K dwarf primaries with companions to 1970 out of 4466, or 44.11$\pm$0.74\% for all separations. Of course, not all flagged K dwarfs will have stellar companions, e.g., some stars flagged with high RV errors may be fast-rotating single stars, or high RUWE values may instead be caused by brown dwarfs or massive planets rather than stars. On the other hand, not all K dwarfs with unseen companions have flags, e.g., close binary twins such as SB2s with no RV data nor flags for any of the other three parameters. We note that there are 68 single K dwarf primaries in RKSTAR with no multiplicity indicators and no published RVs or errors. All have $G$ $\sim$ 8--11, so none are at bright or faint magnitudes that are not well-sampled by \textit{Gaia's} RVS instrument.

Next, we explore the wide stellar MR as a function of projected separation, as described by the histogram in Figure \ref{plot:3plot}(c). We analyze how the stellar MR changes in decadal separation bins from our outer search limit of 30000 AU inward. 

In order to not double count a system that has, for example, companions at both 30 AU and 300 AU, the 80 total systems that have more than one companion are assigned to the smaller bin because it is clear from Figure \ref{plot:3plot}(b) that there are more companions at closer separations. There is admittedly a bias in that hierarchical triples with a close pair and a single wide companion will fall in the closer separation bin, unless the primary's close companion is not resolved, then it will fall in the further bin. Hierarchical triples with an isolated primary and a wide binary will be included in the wider bin as well, regardless of whether or not that wide companion is resolved as a binary. 

At the widest separations from 3000--30000 AU, there are 111 K dwarfs with stellar companions, yielding a MR of 2.49$\pm$0.23\%. From 300-3000 AU there are 377 with stellar companions, for a rate of 8.44$\pm$0.42\%, and from 30-300 AU, there are 480 with stellar companions, for a rate of 10.75$\pm$0.46\%. Even though the closest separation bin is not complete because of unresolved systems --- 30 AU at 50 pc results in a separation of only 0\farcs6, a regime incomplete for \textit{Gaia} detections of stellar companions --- we find that smaller separations are preferred for K dwarf companions. Summing these three bins, we find a total of 968 unique K dwarfs with stellar companions, corresponding to a MR of 21.67$\pm$0.62\%. There are only 19 RKSTAR primaries with secondaries at projected separations less than 30 AU in our wide companion sample, a MR of only 0.43$\pm$0.10\%, however this regime is very incomplete. Given the large set of candidate unresolved companions discussed above, this is clearly a rich realm to be explored.


To assess the completeness of bins of wide companions beyond 30 AU, we have to look at what is effectively a Malmquist bias.
Because of \textit{Gaia}'s limit of $G$ = 20.7, companions would be detected only to $M_G$ = 17.2 at the sample horizon of 50 pc. Low luminosity red dwarfs near the end of the main sequence at $M_G$ = 17.8 would begin to be lost at 38.02 pc, a distance beyond which most RKSTAR primaries are found. A difference in multiplicity rates within and beyond this boundary indicates it is possible there are missing wide companions because {\it fewer} are found at large distances: within 38.02 pc, 441 of 1869 (23.60 $\pm$ 0.98\%) primaries have companions, while beyond 38.02 pc, 546 of 2597 systems (21.02 $\pm$ 0.80\%) have companions. This implies that RKSTAR is missing 2.6\% of wide companions beyond 38.02 pc. 
However, additional companions will be lost at close separations at further distances given the trend that there are more companions at closer separations (see the histogram in Figure \ref{plot:3plot}). This is supported because there are {\it more} stars flagged to have unseen companions at larger distances: within 38.02 pc, 358 of 1869 (19.15\% $\pm$ 0.91\% are flagged), while beyond 38.02 pc, 625 of 2597 systems (24.07\% $\pm$ 0.84\%) are flagged, a difference of 4.9\%. Therefore, it is unlikely there are many missing wide low luminosity companions in this edition of RKSTAR.









\subsection{Luminosity Function Using $M_G$}

To derive the LF for K dwarfs, photometric magnitudes are needed in the same filter for each RKSTAR primary and any K dwarf secondaries. Because every K dwarf primary and K dwarf companion has a $G$ magnitude and a parallax, here we present the LF using $M_G$. Of course, all LF determinations are subject to the filter used, but $M_G$ certainly provides a valuable description of the K dwarf LF.

\begin{figure*}[ht] 
    \includegraphics[scale=0.42]{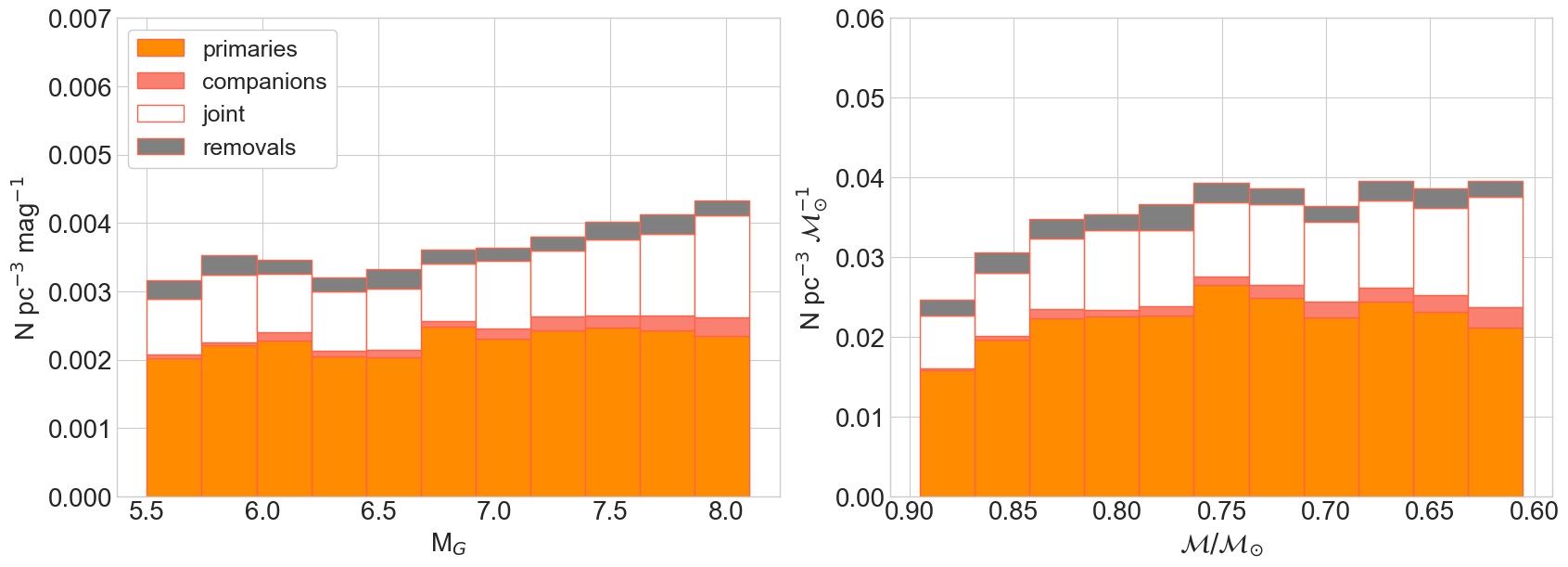}
    \caption{\label{plot:LFMF} The left panel shows the luminosity function (LF) of K dwarfs scaled by the number of stars per cubic parsec per absolute \textit{Gaia} magnitude, as a function of $M_G$. Single K dwarf primaries in RKSTAR are shown in orange; these have no indications of close companions in \textit{Gaia}. Wide companions in RKSTAR that are also K dwarfs are shown in pink. K dwarf primaries in RKSTAR with at least one multiplicity flag in \textit{Gaia} are shown in white; these are considered to have ``joint" photometry, and many will eventually be split into components, resulting in multiple entries at fainter $M_G$ values than given here. K dwarf ``removals" from RKSTAR are shown in gray; these have higher mass or white dwarf primaries (see Appendix \ref{sec:removals}), but are recaptured here because they contribute to this portion of the solar neighborhood LF. The right panel shows the mass function (MF) of K dwarfs scaled by number of stars per cubic parsec per solar mass, as a function of mass from 0.895 $M_{\odot}$ to 0.606 $M_{\odot}$. Colors are the same as in the left panel. Data values for the tops of these two histograms are given in Table \ref{tab:heights}.} 
    \scriptsize
\end{figure*}

The derived LF for K dwarfs is shown with the histogram in Figure \ref{plot:LFMF} (left), spanning the range of $M_G$ = 5.5--8.1 described for K dwarfs in $\S$\ref{sec:kprim}. We use 11 bins, each of which is 0.236 magnitudes in width. Populations in each bin include RKSTAR primaries, companion K dwarfs, possible multiple K dwarfs, and removed K dwarfs. The removals, except for the bad parallax stars, K dwarfs outside of 50 pc, and T Tauri M dwarfs, are included here in order to present the most complete LF possible for K dwarfs in the solar neighborhood, even though they are not in RKSTAR. The data for the peak bin heights used to create this histogram, as well as the MF in the right panel of Figure \ref{plot:LFMF}, are given in Table \ref{tab:heights}.

The LF for K dwarfs exhibits a slow rise from the brightest to faintest stars. This slow increase is in contrast to the LF for M dwarfs described in the companion RMSTAR paper \citep{2026arXiv260917729L}, which has a clear turnover near $M_G = 10.8$.

For the portions of the LF representing stars flagged as possible close multiples, as these systems are resolved into two or more components, the single entry in the histogram will split into at least two entries at fainter magnitudes, shifting the LF to the right. Additional K dwarfs may also be added via resolutions of close multiples of higher mass, such as G dwarfs, although the total populations of more massive primaries within 50 pc potentially hiding K dwarf companions is not anticipated to be large. Finally, a few K dwarfs in the faintest bins may prove to be close pairs of M dwarfs and will be lost from the LF shown. Conversely, K dwarfs may be gained from the G dwarf sequence although a fewer number is anticipated. Overall, given the balance of these shifts, we expect that the LF shown that includes a total of 984 K dwarfs will shift slightly to fainter stars, and the overall slight increase toward fainter K dwarfs will remain.

\begin{deluxetable}{cc|cc}[h]

\tablewidth{0pt}
\tablecaption{Luminosity Function (LF) and Mass Function (MF) Bin Widths and Heights (Figure \ref{plot:LFMF})} 
\label{tab:heights}
\tablehead{\multicolumn{2}{c}{\textbf{Luminosity Function}} & \multicolumn{2}{c}{\textbf{Mass Function}} \\ \colhead{Bin Width}  & \colhead{Bin Height} & \colhead{Bin Width} & \colhead{Bin Height}}
\startdata
5.500--5.736  & 0.00317&0.895--0.869&0.02464\\
5.736--5.973  & 0.00353&0.869--0.842&0.03058\\
5.973--6.209  & 0.00346&0.842--0.816&0.03478\\
6.209--6.445  & 0.00321&0.816--0.790&0.03541\\
6.445--6.682  & 0.00332&0.790--0.763&0.03660\\
6.682--6.918  & 0.00361&0.763--0.737&0.03937\\
6.918--7.155  & 0.00364&0.737--0.711&0.03858\\
7.155--7.391  & 0.00380&0.711--0.685&0.03636\\
7.391--7.627  & 0.00402&0.685--0.658&0.03961\\
7.627--7.864  & 0.00412&0.658--0.632&0.03858\\
7.864--8.100  & 0.00433&0.632--0.606&0.03953\\ 
\enddata
\vspace{-.8cm}
\end{deluxetable}

\subsection{Mass Function}

\subsubsection{Estimating Masses Using $M_V$}

Although $G$ magnitudes and $M_G$ values are now widely available for K dwarfs within 50 pc, there is no high-quality MLR in $M_G$ to make the conversions to mass for the MF, although a first attempt is presented in \cite{2023A&A...678A..19C}. Instead, we will convert $M_G$ to $M_V$ ($\S$\ref{sec:MGtoMV}), build an MLR using $M_V$ ($\S$\ref{sec:mlrKM}) because measurements of individual components in binaries {\it do} have individual measurements in $V$, and use that MLR to estimate masses for all K dwarfs in the sample to produce the MF ($\S$\ref{sec:MF}). $G$ photometry is available for effectively all resolved K dwarfs within 50 pc, so these are preferred to collecting $V$ magnitudes from many different sources, many of which may not resolve systems that are resolved by \textit{Gaia}.

\subsubsection{Conversions of $M_G$ to $M_V$ for K and M Dwarfs} \label{sec:MGtoMV}

\begin{figure} 
    \centering
    \includegraphics[scale = 0.65]{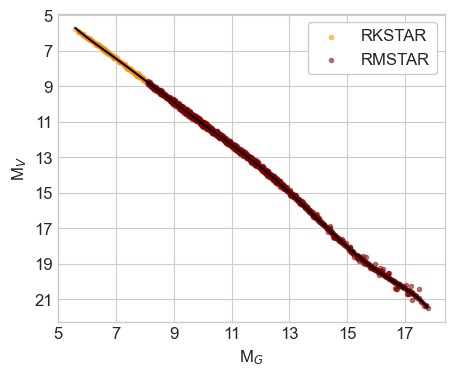}
    \caption{\label{plot:MVvsMG} $M_V$ vs.~$M_G$ relation for 155 K dwarfs in RKSTAR (orange) plus 1168 primary M dwarfs from RMSTAR (red) that have both $G$ and $V$ photometry and parallaxes. The black line shows the selected 7$^{th}$-degree least-squares polynomial fit to the data used to convert $M_G$ to $M_V$.}
    
\end{figure}

All K dwarf $M_G$ values were converted to $M_V$ using the relation shown in Figure \ref{plot:MVvsMG}. This is the same relation described in the RMSTAR sample paper \citep{2026arXiv260917729L}, where full details can be found. Briefly, the relation was created using 155 K dwarfs with $V$ photometry from \cite{2010MNRAS.403.1949K} and 1168 M dwarfs with $V$ primarily from the CTIO/SMARTS 0.9m, augmented with additional photometry from various sources. Stars in the combined set of 1323 all have $G$ and $V$ photometry as well as parallaxes. The blended set of K and M dwarfs is used to provide a smooth transition across the adopted K/M dwarf boundary at $M_G$ = 8.1.  Only presumed single K and M dwarfs with no close companion indicators were used, and one iteration of 30$\sigma$ sigma-clipping (30$\sigma$ was chosen due to the large number of data points making 1$\sigma$ very small) was applied to remove any stars having poor or blended photometry from background sources. The resulting relation spans $M_G$ = 5.5--17.8 and $M_V$ = 5.7--21.5. The 7$^{th}$-degree least squares polynomial fit used for the conversions is shown and has the form of Equation \ref{eq3}, with coefficients given in Table \ref{tab:coeffs}.

\begin{equation} \label{eq3}
\begin{split}
    M_V = C_7 \ast M_G^7
    + C_6 \ast M_G^6
    + C_5 \ast M_G^5 
    + C_4 \ast M_G^4 \\
    + C_3 \ast M_G^3
    + C_2 \ast M_G^2 
    + C_1 \ast M_G 
    + C_0
    \end{split}
\end{equation}

\begin{deluxetable}{cc}[h]
\tablewidth{0pt}
\tablecaption{Equation \ref{eq3} Coefficients for $M_V$--$M_G$ Relation (Figure 9) \label{tab:coeffs}}
\tablehead{\colhead{Coefficient}  & \colhead{Value}}
\startdata
    $C_7$ & $+$0.000013832468  \\ 
    $C_6$ & $-$0.001085459656  \\ 
    $C_5$ & $+$0.035538756248  \\ 
    $C_4$ & $-$0.628958956753  \\
    $C_3$ & $+$6.498424582056  \\ 
    $C_2$ & $-$39.209614240081  \\ 
    $C_1$ & $+$129.200435007524 \\ 
    $C_0$ & $-$175.505733986850 \\ 
\enddata
\vspace{-0.8cm}
\tablecomments{...}
\end{deluxetable}

\subsubsection{Mass-Luminosity Relation for K and M Dwarfs} \label{sec:mlrKM}

A reliable MLR having more than a few K dwarfs with high-quality masses does not currently exist. Initial MLRs in the $VJHK$ filters based on 37 stars spanning 0.08--1.0 M$_{\odot}$ included only $\sim$10 K dwarfs \citep{1993AJ....106..773H}. \cite{2010A&ARv..18...67T} published a set of 190 detached stars in binaries with $M_V$ values and mass determinations of 3\% or better, but the sample included only nine K dwarfs. \cite{2023A&A...678A..19C} derived an MLR at $M_G$ for 62 systems of GKM stars using astrometric orbits in the \textit{Gaia} Non-Single Star Catalog, SB2 orbits from the Ninth Spectroscopic Binary Catalog (SB9), Apache Point Observatory Galactic Evolution Experiment (APOGEE) imaging, and a few supplemental low-mass systems. While the mass errors are rather large in that effort, GDR4 is expected to give information for many thousands of binary orbits, and will provide epoch astrometry and RV measurements that should yield a superb MLR for main sequence stars. 

\begin{figure}[h!]
    \includegraphics[scale=0.6]{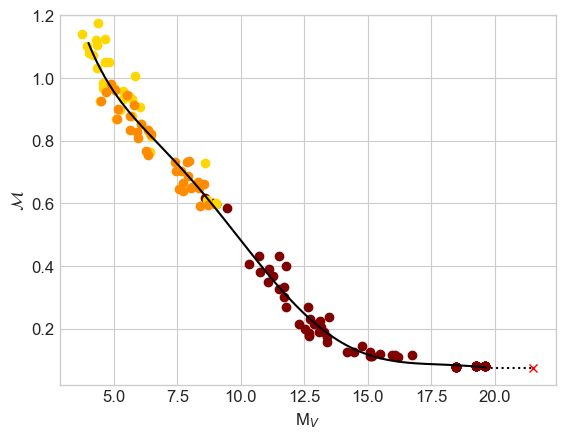}
    \caption{\label{plot:MLRplot} The mass-luminosity relation (MLR) for dwarfs with masses of 1.2 $M_{\odot}$ down to the end of the stellar main sequence at 0.075 $M_{\odot}$. Gold points are from \cite{2010A&ARv..18...67T} orange points are from \cite{2015ASPC..496..164S}, and red points are from \cite{2016AJ....152..141B}. Weights are added to the final 3 points to provide a smooth transition from the lowest mass stars reported to the expected end of the main sequence. The dotted line to the red x indicates where we assign $M$ = 0.075$M_\odot$ for all stars.
    \scriptsize}
\end{figure}

For now, we build a new MLR sufficient for the purpose of converting $M_V$ values to masses for the K dwarf MF. To prevent discontinuities at both ends of the K dwarf sequence that spans $M_V$ = 5.57--8.78 (derived using the $M_G$ = 5.5--8.1 limits and the $M_G$ to $M_V$ relation above), we create the MLR spanning $M_V$ = 3.75--21.49 shown in Figure \ref{plot:MLRplot}. The masses used in this MLR are all measured using dynamical techniques and come from three sources: (1) GKM dwarfs with masses of 0.599--1.174 $M_{\odot}$ from \cite{2010A&ARv..18...67T}, (2) a selection of GKM dwarfs with deconvolved $M_V$ values and masses of 0.590--0.981 $M_{\odot}$ in DEBCat, the Detached Eclipsing Binary Catalog \citep{2015ASPC..496..164S}, and (3) M dwarfs with masses of 0.076--0.616 $M_{\odot}$ from \cite{2016AJ....152..141B}. The latter source provides only three stars with masses less than 0.10 $M_{\odot}$, so the MLR has been anchored by giving these three points additional weight. This eliminates aphysical upturns in the MLR at the lowest masses. For masses less than the lowest mass, GJ 2005C at $M_V$ = 19.63$\pm$0.08, which has a measured mass of 0.079$\pm$0.020 $M_{\odot}$, we assume all stars have masses of 0.075 $M_{\odot}$, where the nominal mass end of the stellar main sequence is located.  Additional accurate masses are needed for stars below 0.10 $M_{\odot}$ and we predict that close companions revealed during the Speckle Imaging and Radial Velocity Surveys of RKSTAR and RMSTAR primaries and the release of epochal astrometry and RVs in GDR4 will provide many appropriate systems.



We fit a 6th-order least squares polynomial to the points in Figure \ref{plot:MLRplot}. We recommend not using this fit beyond $M_V$ = 19.63, where below this we assign all masses to be 0.075 $M_\odot$. This curve is of the form given in Equation \ref{eq4}, with the coefficients listed in Table \ref{tab:coeffsmlr}. With this MLR in hand, we can now convert $M_G$ to $M_V$, then the $M_V$ values for RKSTAR K dwarfs and their lower mass companions to mass, down to the hydrogen burning limit.

\begin{equation}\label{eq4}
\begin{split}
    Mass = C_6 \times M_V^6 
    + C_5 \times M_V^5 \\ 
    + C_4 \times M_V^4
    + C_3 \times M_V^3 
    + C_2 \times M_V^2 
    + C_1 \times M_V + C_0
\end{split}
\end{equation}

\begin{deluxetable}{cc}[h] 
\tablewidth{0pt}
\tablecaption{Equation \ref{eq4} Coefficients for Mass-Luminosity Relation (MLR, Figure 10) \label{tab:coeffsmlr}}
\tablehead{\colhead{Coefficient}  & \colhead{Value}}
\startdata
    $C_6$ & $+$0.000001092651  \\ 
    $C_5$ & $-$0.000088325783  \\ 
    $C_4$ & $+$0.002820170527  \\
    $C_3$ & $-$0.044999360797  \\ 
    $C_2$ & $+$0.377686299093  \\ 
    $C_1$ & $-$1.677000393021 \\ 
    $C_0$ & $+$4.020343478364 \\ 
\enddata
\vspace{-0.8cm}
\tablecomments{...}
\end{deluxetable}

\subsection{Mass Function Result} \label{sec:MF}

The right panel of Figure \ref{plot:LFMF} showcases the MF for all K dwarfs within 50 pc in a stacked histogram spanning 0.606--0.895 $M_{\odot}$ with 11 bins each 0.026 $M_{\odot}$ in width. The MF does not include K dwarf companions at separations smaller than \textit{Gaia}'s limits and there are also anticipated to be some unresolved K dwarf companions attached to higher mass primaries not yet included.

Generally, the MF rises gently from 0.90 to 0.75 $M_{\odot}$, then appears to be flat down to 0.60 $M_{\odot}$. Given that there are $\sim$400 K dwarfs in each bin, these two trends may hold, although resolutions will split many multiples into two or more entries at lower masses, and improvements to the MLR may shift estimated masses a bit. The data for the peak bin heights used to create this histogram, as well as the LF in the left panel of Figure \ref{plot:LFMF}, are given in Table \ref{tab:heights}.

\section{Discussion} \label{sec:disc}

Next, we discuss caveats related to this edition of RKSTAR and provide a few details for future improvements, followed by comparisons to the Gaia Catalogue of Nearby Stars and other MR, LF, and MF determinations for K dwarfs. We then briefly discuss K dwarfs in moving groups and the synergy between the RKSTAR and RMSTAR efforts.

\subsection{RKSTAR 2026 Caveats}

RKSTAR is effectively complete for primaries and wide companions, but certainly not complete for close companions --- this is an active area of research by our group now. Nonetheless, there are likely to be a few missing primaries, a few extra primaries, and a few missing wide companions, and each of these categories offers opportunities for catalog improvements. Missing close companions have been discussed in various previous sections and will not be revisited here.

\subsubsection{Missing Primaries} \label{sec:missprim}

\textbf{Overluminous K Dwarfs Masquerading as G Dwarfs --- Multiples}

A set of K dwarf primaries that are close multiples with combined fluxes from two or more components sufficient to lift them above $M_G$ = 5.5 will not yet be in RKSTAR. In an extreme case, an unresolved triple system of K dwarfs each with $M_G$ = 5.5 would be 1.2 mag brighter, resulting in a source with $M_G$ = 4.3.

To evaluate the pool of such systems, we gather a sample of 1765 sources (1708 from GDR3, 41 from GDR2, and 16 from \textit{Hipparcos}) within 50 pc with $M_G$ = 4.3--5.5. Most of these will be G dwarfs, so we make a color cut at the second bluest K dwarf in RKSTAR based on $BP-RP$ color. The bluest K dwarf in RKSTAR, RKS1955$+$1044 (HD 188510), is not used as the cutoff because it is an outlier with $BP-RP$ = 0.835 compared to the next three at $BP-RP$ = 0.860, 0.886, and 0.891 --- it is likely a rare halo star given its extreme GDR3 RV of $-$192 km/s. The second bluest RKSTAR primary with $BP-RP$ = 0.860 has been characterized as an extremely metal poor halo K0 dwarf with $[Fe/H] \approx -3$ by \cite{2003AJ....126.2048G}, providing a good ``bluest" K dwarf comparison star. Establishing a blue cutoff at $BP-RP$ = 0.860 reduces the candidate set of overluminous multiples to 952 sources. We then adopt the same limits from our multiplicity flag analysis ($\S$\ref{sec:ind}), except for the RV error flag for which we adopt a limit of 0.223 km/s in the effectively flat RV error regime of $G$ $\leq$ 7 ($M_G$ $\leq$ 5.5), resulting in a list reduced to 310 sources that are potential unresolved multiples with colors appropriate for K dwarfs and that have $M_G$ = 4.3--5.5. In this magnitude range, there are also 29 stars without RVs in GDR3 that have no other multiplicity flags; these may also be unresolved K dwarfs pairs, although there are other reasons why the RVs may not be reported (see $\S$\ref{sec:erv}). GDR4 will provide epoch data in many dimensions, e.g., photometry, astrometry, and RVs, and should thereby allow us to identify many of these unresolved K dwarf multiples that can then be added to RKSTAR.

\textbf{Overluminous K Dwarfs Masquerading as G Dwarfs --- Young Stars}

There will be a modest number of young K dwarfs missing from RKSTAR that are overluminous and have not yet settled onto the main sequence. The Hyades is the only star cluster identified with 50 pc, but at an age of $\sim$750 Myr\footnote{Ages in this discussion adopted from \cite{2018ApJ...856...23G}}, Hyades K dwarfs are not particularly young and are not elevated above the mean main sequence. However, there are members of the TW Hya ($\sim$ 10 Myr) association, $\beta$ Pic ($\sim$20 Myr) moving group, the Tuc-Hor ($\sim$40 Myr) association, and the AB Dor ($\sim$120 Myr) moving group for which the most luminous K dwarf members may be brighter than $M_G$ = 5.5. In Figure 1 of \cite{2022AJ....164..174H}, K dwarfs in $\beta$ Pic are elevated above the main sequence by $\sim$0.5--1 mag (as will be members of TW Hya, although none are included in that plot), while Tuc-Hor members are blended into the binary sequence and AB Dor members are virtually indistinguishable from the main sequence of field stars. As described in \cite{2026AJ....171..175H}, 9\% of 580 K dwarfs within 33 pc are younger than 1 Gyr or active, but only a few of these such stars will be (a) among the more massive K dwarfs, and (b) so young to be elevated above the $M_G$ = 5.5 cutoff. Thus, we anticipate that only a few very young K dwarfs are missing from RKSTAR. These stars can be recovered spectroscopically by looking for lithium features and/or H$\alpha$ in emission, or perhaps using photometric variability indicators.

\textbf{K Dwarf Multiples with No Astrometry in \textit{Gaia} or \textit{Hipparcos}}

RKSTAR contains all K dwarfs that are the primary stars in their systems with parallaxes of at least 20 mas in \textit{Gaia} and \textit{Hipparcos}. Still, there is likely a small remaining set of systems for which astrometric solutions are not available because they are close binaries or in very crowded fields near the Galactic plane.  Presumably, most of these will be recovered in GDR4. We anticipate that this list of systems is small via a comparison to the analysis of the thoroughly characterized 10 pc sample described in \cite{2024ARA&A..62..593H}. Of the 269 stellar systems within 10 pc, 22 (8\%) do not have astrometric solutions for any of their components in GDR3. Of these, 14 have astrometry from GDR2 or \textit{Hipparcos} and the remaining 8 are relatively faint M dwarf multiples. None of the K dwarf primaries within 10 pc are without astrometry, so the set of K dwarfs out to 50 pc not yet having a parallax is not likely to be large. 




\subsubsection{Extra Primaries} \label{MKmult}

\textbf{Overluminous M Dwarfs Masquerading as K Dwarfs --- Multiples} 

The faintest K dwarfs in RKSTAR have $M_G$ = 8.1, but unresolved M dwarf systems may be in RKSTAR if their fluxes are sufficient to lift them above this cutoff. An extreme case of three $M_G$ = 8.1 M dwarfs appearing as an unresolved source would have $M_G$ = 6.9. A total of 2227 K dwarfs in RKSTAR have $M_G$ = 6.9--8.1, but if we consider only objects that are flagged by our multiplicity indicators, the sample contracts to 718, of which 496 are flagged for RUWE, 235 for IPDfmp, 383 for RVerr, and 154 for NSS. In addition, 164 do not have published RVs, possibly indicating that they are double-lined M dwarf binaries. Of course, many of these entries are not triples, and many have companions much fainter than their primaries --- compare the wide companion $\Delta$$G$ distribution in Figure \ref{plot:3plot}(a), so we expect the number of unresolved M dwarf multiples in RKSTAR to be small as well.

\textbf{Overluminous M Dwarfs Masquerading as K Dwarfs --- Young Stars} \label{MKyoung}

A set of young M dwarfs parallel to the young K dwarfs in moving groups and associations described above may be found within 50 pc. M dwarfs take longer to reach the main sequence than K dwarfs, and therefore may be ``gained" to RKSTAR in larger numbers than K dwarfs are ``lost". In $\S$\ref{sec:remoSC}, we discuss the removal of the young ($\sim$20 Myr) star AU Mic, which has $M_G$ = 7.9, as well as the removal of four T Tauri M Dwarfs in the TW Hya association ($\sim$10 Myr). The TW Hya stars were flagged and removed for being suspiciously high above the main sequence, even beyond typical binaries, with the brightest at $M_G$ = 6.96. These stars can be found in the removals catalog (Appendix \ref{sec:removals}), with the most extreme case listed as \textit{Gaia} DR3 $5398663566249861120$ (CD$-$33 7795). Only a few young stars have so far been identified and removed from this version of RKSTAR, and others are likely lurking in the part of the HR diagram of Figure \ref{plot:HRd}(b) where binaries are found. In \cite{2018A&A...620A.172Z}, 20 Myr PARSEC isochrones for young M stars overlap with the binary ZAMS ($\sim$0.75 mag above the main sequence of field stars) and appear indistinguishable from the binary ZAMS for the entire K dwarf sequence. We note that AU Mic and the 4 T Tauri M dwarfs removed span $BP-RP$ = 2.11--2.52, where 28 RKSTAR primaries fall in this range. Of these, only three show no indications of multiplicity from our analysis (and 2 have no published RVs), so many of these are likely unresolved M dwarf multiples rather than young stars. Future efforts will focus on identifying both young K and M dwarfs using space motions to link stars to young associations or moving groups, as well as via spectral indicators such as H$\alpha$ in emission and lithium in absorption.

\subsubsection{Missing Wide Companions}

In $\S$\ref{sec:missedcomp}, we discussed four categories of wide companions that may be missing from this edition of RKSTAR. The first two categories --- mismatched parallaxes/proper motions and missing astrometry --- may be recovered with extended astrometric datasets forthcoming in GDR4. Some companions with modest separations of 0\farcs5--1\farcs0 may also be evident in GDR4. The fourth category of companions, those too faint for \textit{Gaia}, will not be revealed in GDR4, but may be recovered, at least in the south, via deeper images from the Rubin Observatory. Overall, it is difficult to estimate how many wide companions are missing from this edition of RKSTAR, although given the rather precipitous dropoff in the companion population shown in Figure \ref{plot:3plot}(a), we anticipate that the number of missing wide companions due to faintness is not large.

\subsection{RKSTAR Comparison to the Gaia Catalogue of Nearby Stars}

A comparison of RKSTAR to the \textit{Gaia} Catalogue of Nearby Stars (containing all \textit{Gaia} Early Data Release 3 sources within 100 pc) \citep{2021A&A...649A...6G} reveals 4375 K dwarf primaries that are recovered within 50 pc. The 91 primaries not in this list are from GDR2 (53) and \textit{Hipparcos} (38), highlighting the importance of supplementing GDR3 with these catalogs. Of course, the 100 pc list presents {\it all} stars presumed to be within that horizon, rather than vetting individual objects for a particular class, such as the K dwarfs of the RKSTAR effort. Additional value of RKSTAR includes sample scrubbing for entries that are not K dwarfs, evaluation and matching of wide companions to primaries, and the detailed investigation of sample subsets likely to be multiples that are the targets of ongoing work.

\subsection{Multiplicity Rate Comparisons} \label{MRcomp}

The most relevant study related to K dwarf multiplicity in a volume-limited sample is that of \cite{2010ApJS..190....1R}, who examined stars within 25 pc and found an MR of 50$\pm$4\% for F6--G2 dwarfs and 41$\pm$3\% for G2--K3 dwarfs. Given that more massive stars tend to have higher MRs (see summary in \cite{2019AJ....157..216W}), it is a little surprising that the MR of 44.11$\pm$0.74\% here for our sample of K dwarfs, derived by assuming all stars flagged via Gaia multiplicity parameters are in fact multiples, is consistent with the MR for the G2--K3 subsample. We surmise that either not all of the stars with flags are really multiples and the MR for K dwarfs is somewhat lower, or that we are more efficiently recovering companions than was accomplished in the previous effort.

In Table \ref{tab:MFcomp}, we compare bins of decadal physical separations of the RKSTAR wide companion and total MR to similar measurements for K dwarfs in \cite{2010ApJS..190....1R} with 5.5 $\leq$ $M_G$ $\leq$ 8.1 extracted from their Table 3. We also include the MRs for RKSTAR within and beyond 38.02 pc, where stellar companions may be lost because of Gaia's faint limit. The MR for companions at separations $\leq$30 AU is by no means complete for RKSTAR, as can be seen by comparison to the MR of \cite{2010ApJS..190....1R}, in which companion detection methods at close separations were included. The MRs from 30--300 AU are relatively consistent across all four MR columns, although the MR is somewhat lower beyond 38.02 pc in RKSTAR (see $\S$\ref{sec:mult}). MRs in the 300--3000 AU bin agree across all four MR columns. In the 3000--30000 AU bin, \cite{2010ApJS..190....1R} is empty because although companions do exist at these large separations, all have closer companions and are assigned to the closer bins (see $\S$\ref{sec:mult}) --- most of these systems are hierarchical triples. Finally, the total RKSTAR MR, which includes stars flagged as likely close multiples using the four \textit{Gaia} multiplicity parameters, is somewhat higher than that in \cite{2010ApJS..190....1R}, although with further work the MR may drop slightly given that some stars flagged as multiples may not prove to be so.




\begin{deluxetable}{lcccc}\label{tab:MFcomp}
\tablewidth{0pt}
\tablecaption{Multiplicity Rate Comparisons}
\tablehead{\colhead{Bins}  & \colhead{RKSTAR MR} & \colhead{RKSTAR ($\leq$38.02 pc)} & \colhead{RKSTAR ($>$38.02 pc)} & \colhead{\cite{2010ApJS..190....1R}}}
\startdata
Total Systems &              4466 &             1869 &             2597 &             156  \\
\hline
   $\leq$30 AU&   0.43$\pm$0.10\% &  0.75$\pm$0.20\% &  0.19$\pm$0.09\% & 17.95$\pm$3.07\% \\
    30--300 AU&  10.75$\pm$0.46\% & 11.72$\pm$0.74\% & 10.05$\pm$0.59\% & 12.18$\pm$2.62\% \\ 
  300--3000 AU&   8.44$\pm$0.42\% &  8.72$\pm$0.65\% &  8.24$\pm$0.54\% &  8.33$\pm$2.21\% \\ 
3000--30000 AU&   2.49$\pm$0.23\% &  2.41$\pm$0.35\% &  2.54$\pm$0.31\% &              0\% \\ 
      Wide MR &  22.10$\pm$0.62\% & 23.60$\pm$0.98\% & 21.02$\pm$0.80\% &      ...         \\
\hline
     Total MR &  44.11$\pm$0.74\% & 42.75$\pm$1.10\% & 45.09$\pm$0.98\% & 38.46$\pm$3.90\% \\ 
\enddata
\tablecomments{Multiplicity rate comparisons between the entirety of RKSTAR, the inner shell within which all wide stellar companions should be detectable by \textit{Gaia} ($\leq$38.02 pc), the outer shell within which some very low mass M dwarf companions may be missed ($<$38.02 pc), and stars in \cite{2010ApJS..190....1R} with 5.5 $\leq$ $M_G$ $\leq$ 8.1.}
\end{deluxetable}

\subsection{Luminosity Function Comparisons}

Here we compare the heights and trends in the RKSTAR LF (left panel of Figure \ref{plot:LFMF}) to previous determinations in literature that cover our defined range for K dwarfs (5.5 $\leq$ $M_G$ $\leq 8.1$). There are 11 bins for this $M_G$ range in Figure 16 of \citep{2021A&A...649A...6G}, with bin widths and locations essentially the same as our 11 bins. The two LFs are virtually identical throughout the K dwarf regime, with densities of 3.2--4.3 $\times$ $10^{-3}$ (see our values in Table \ref{tab:heights}) and a slight rise from bright to faint K dwarfs.


The Wielen dip \citep{1974HiA.....3..395W} is an observed decrease in the LF noticed in a sample of stars within 25 pc caused by the increased importance of H$-$ opacity in the atmospheres of K dwarfs near a specific mass. This dip was observed to occur at $M_V$ = 7, which corresponds to $M_G$ = 6.6 via our $M_G$ to $M_V$ relation in Figure \ref{plot:MVvsMG}. In our LF, the left panel of Figure \ref{plot:LFMF}, we do see a dip in the two bins spanning $M_G$ = 6.25--6.75. However, the range of $M_G$ = 6.25--6.75 noted for the Wielen dip in the LF corresponds to masses of 0.76--0.81 $M_{\odot}$, where there is no corresponding dip in the high mass resolution MF for K dwarfs (right panel of Figure \ref{plot:LFMF}). \cite{2021A&A...655A..45G} suggest the dip should occur instead at $M_G$ $\sim$ 7.0 and mass $\sim$0.7 $M_{\odot}$, and we do see a slight dip in our corresponding mass bin at 0.69--0.71 $M_{\odot}$, but this location matches to slightly fainter stars with $M_G$ = 7.2--7.4 and $M_V$ = 7.7--7.9. Because these ``dips" in the LF and MF do not correspond to each other, the detection of the Wielen dip in this work is inconclusive.


\subsection{Mass Function Comparisons}

\begin{figure}[ht] 
    \centering
    \includegraphics[scale=0.52]{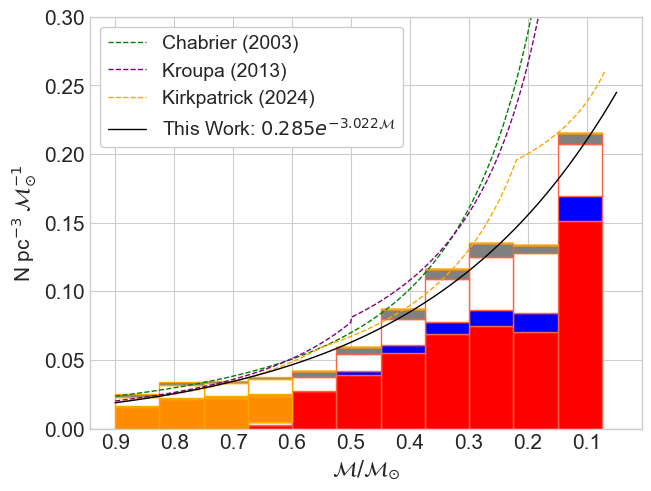}
    \caption{\label{plot:LFMFcomp} The mass function (MF) for K and M dwarfs from the RKSTAR and RMSTAR catalogs. In orange are K dwarf primaries within 50 pc, in pink are K dwarfs companions, in white are K dwarfs with indications of hidden multiplicity, and in gray are K dwarfs removed from RKSTAR because they are companions to higher mass stars or white dwarfs. In red are M dwarf primaries within 25 pc, in blue are M dwarf companions, and white and gray represent the same categories as for K dwarfs. The solid line is an exponential function of the form $\xi(\mathcal{M}) = 0.285e^{-3.022\mathcal{M}}$ fit to the top of the histogram. MFs are shown from three other publications for comparison.}
    \scriptsize
\end{figure}

There have not been any previous comprehensive studies of the MF for K dwarfs, so here we compare our MF to the mass range incorporated in other studies that were typically focused on M dwarfs. To gain a comprehensive understanding of the MF in the solar neighborhood, we combine results of the RKSTAR and RMSTAR efforts in Figure \ref{plot:LFMFcomp}, where we fit the MF from the most massive K dwarfs down to the end of the stellar main sequence using results from the work here along with those from RMSTAR \citep{2026arXiv260917729L}. The result is a smoothly increasing MF through K and M dwarfs, and we fit the trend using a single exponential function of the form $\xi(\mathcal{M}) = 0.285e^{-3.022\mathcal{M}}$, represented with a green dash-dot line in Figure \ref{plot:LFMFcomp}.

In Figure \ref{plot:LFMFcomp}, we also plot the MFs described in \cite{Chabrier_2003}, \cite{Kroupa_2002}, and \cite{Kirkpatrick_2024}. Ours is a smooth fit rather than a set of piecemeal fits that do not seem warranted for any known astrophysical reason. Overall, the MF we derive is similar to previous published MFs through the K dwarfs, but falls well below the previous determinations for M dwarfs, particularly the very lowest mass stars. It is evident that the MF roughly doubles from 0.90 to 0.60 $M_{\odot}$, then doubles again to 0.30 $M_{\odot}$, and finally doubles again to the end of the main sequence at 0.075 $M_{\odot}$.

\subsection{K Dwarfs in Young Associations, Moving Groups, and Clusters} \label{sec:KMG}

RKSTAR contains members in young associations, moving groups, and clusters, the most famous of which are TW Hya, $\beta$ Pic, Tuc-Hor, AB Dor, and the Hyades. Overall, $\sim$9$\%$ of 580 K dwarfs within 33 pc are reported to be active and/or younger than 1 Gyr \citep{2026AJ....171..175H}. This sample is being expanded to an all-sky survey of 2198 RKSTAR K dwarfs within 40 pc, for which initial results for 1610 stars are outlined in \cite{2026AAS...24723106C}. From these efforts, we estimate that there are likely to be $\sim$500 active/young stars within 50 pc.

Members of these groups in RKSTAR likely contain a few systems identified to be multiples that are not, in fact, gravitationally bound. At an average distance of $\sim$45 pc, the Hyades cluster presents a particular conundrum when attempting to identify true wide multiples. There are numerous stars in GDR3 in the direction of the Hyades at RA $\sim$ 4h and DEC $\sim$ $+$00--25$^{\circ}$ that have parallaxes of 15--25 mas, proper motions in RA of $+$70 to $+$150 mas/yr and in DEC of $-$70 to $+$15 mas/yr, and RVs of 30--45 km/s.  For this paper, we simply apply the limits described in $\S$\ref{sec:lmc} for parallax and proper motion matches, and require ``companions" to be within the adopted 30000 AU search radius. Matching primaries to companions becomes especially difficult for stars flagged with multiplicity indicators ($\S$\ref{sec:ind}) that result in higher errors in parallaxes and proper motions. For the Hyades, a more rigorous matching treatment is warranted than the regimen used here, as chance alignments increase in the field of a moving group where most stars in a cluster have common distances and dynamics. The identification of true wide multiples in the Hyades and other moving groups is left to a future effort when GDR4 provides refined measurements that may definitively link various stars to one another.
\vspace{-0.3cm}
\subsection{The RMSTAR Catalog}

RKSTAR has a companion catalog known as RMSTAR (RECONS M STAR) that is a similar type of compendium including M dwarf systems within 25 pc \citep{2026arXiv260917729L}. The 2026 version of RMSTAR contains 3352 systems, comparable to the 4466 systems in RKSTAR to enable similarly robust statistical studies. The two efforts have been carried out in parallel to maintain consistency and are used together to provide smooth transitions between K and M stars for calibrations such as conversions between $M_G$, $M_{Hp}$, and $M_V$ (Figures \ref{plot:HIPphot} and \ref{plot:MVvsMG}) and the curve drawn to flag stars with high RV errors (Figure \ref{6panel}). A first science result is the determination that 21.7\% of RKSTAR K dwarfs have wide companions at separations of 30-30000 AU, but only 6.9\% of RMSTAR M dwarfs have companions in the same separation regime. The RKSTAR and RMSTAR combination provides comprehensive lists of similar numbers of K and M dwarfs that together account for 86\% of stars in the solar neighborhood \citep{2024ARA&A..62..593H}. Both lists provide samples suitable for reliable statistical assessments and act as launch pads for further exploration of each stellar type.


\section{Conclusions from RKSTAR 2026}\label{sec:conc}

The goals of the RKSTAR catalog initiative are to provide a volume-limited, volume-complete sample of K dwarf systems within 50 pc of the Sun and to identify and characterize their lower mass companions. K dwarf primaries that define the systems in RKSTAR come from parallax measurements secured by the \textit{Gaia} and \textit{Hipparcos} missions, and this initial version contains wide companions that have also been directly detected in \textit{Gaia} and \textit{Hipparcos}. \textit{Gaia} also provides parameters that can be used as indications of multiplicity of a single source with an unresolved companion that may be revealed by ongoing RECONS efforts utilizing Speckle Imaging and Radial Velocity Surveys, already available confirmations in the literature, as well as epochal astrometry and RVs in GDR4 that will be incorporated into future RKSTAR editions.

Key results from this work include:

$\bullet$ The 2026 version of RKSTAR contains 4466 K dwarf primary stars within 50 pc. Potential modifications of K dwarf systems in future editions are: (1) Missing primaries (see $\S$\ref{sec:missprim}), including up to 310 potential K dwarf binaries brighter than $M_G$ = 5.5, a few brighter due to youth, a few K dwarf multiples that missed astrometry cuts in both \textit{Gaia} and \textit{Hipparcos}, and a few straddling the 50 pc boundary that may in fact be within 50 pc. (2) Extra primaries (see $\S$\ref{sec:mult}), including up to 718 potential M dwarf binaries brighter than $M_G$ = 8.1 and potentially $\sim$28 brighter young M dwarfs (see $\S$\ref{sec:remoSC}). (3) False positives, which include few K dwarfs straddling the 50 pc boundary that may in fact be further than 50 pc in GDR4 and few chance alignment companions in the region of sky of Hyades (see $\S$\ref{char}). (4) Missing companions, which includes possibly dozens of $\sim$few arcsecond or below new resolutions in GDR4, few unresolved multiples without astrometry that are companions to our primary K dwarfs, and few to zero new low luminosity red dwarfs ($M_G$ fainter than 17.2) that would begin to be lost at $\sim$38 pc (see $\S$\ref{sec:mult}).

$\bullet$ There are 987 K dwarf systems with wide companions separated by 0\farcs522 to 1019\farcs154 that are resolved in \textit{Gaia} and \textit{Hipparcos} data. Of the 1076 wide companions identified, 189 are K dwarfs, 879 are M dwarfs, four are brown dwarfs, and five are of types yet to be determined. For wide stellar companions, this results in a multiplicity rate (MR) of 22.10$\pm$0.62\%. Nearly all (968) are at projected separations $\geq$30 AU, a separation regime which is anticipated to be nearly complete, yielding a MR of 21.67$\pm$0.62\%.  

$\bullet$ The K dwarf MR drops from close to far realms, with rates of 
10.75\% $\pm$ 0.46\% at 30--300 AU,
8.44\% $\pm$ 0.42\% at 300--3000 AU, and 
2.49\% $\pm$ 0.23\% at 3000-30000 AU, indicating that more compact systems are preferred.


$\bullet$ A total of 984 ``single" K dwarf primaries have been identified to be possible close multiples using four \textit{Gaia} parameters. If all are truly multiples (most, but not all, are expected to be), the K dwarf multiplicity rate would climb to 44.11$\pm$0.74\%. 

$\bullet$ The luminosity function (LF) for K dwarfs slowly increases from the brightest K dwarfs at $M_G$ = 5.5 to the faintest at $M_G$ = 8.1. The LF will shift to (slightly) fainter magnitudes when close multiple systems are resolved. The detection of the Wielen dip is inconclusive.

$\bullet$ The mass function (MF) rises from 0.90 to 0.75 $M_{\odot}$ and is then flat from 0.75 to 0.60 $M_{\odot}$. When combined with the MF for M dwarfs from the RMSTAR effort, we determine a unified MF that rises from 0.90 $M_{\odot}$ to the end of the main sequence at 0.075 $M_{\odot}$ --- a factor of 12 in mass --- that is represented by a smooth exponential function of the form $\xi(\mathcal{M}) = 0.285e^{-3.022\mathcal{M}}$. As with the LF, the rise in the numbers of lower mass stars will become somewhat steeper when close companions are resolved and included.

We consider these MR, LF, and MF determinations to be the best currently available for K dwarfs. These act as good starting points for expansion and improvements based primarily upon the resolution of the large set of candidate close multiples, as well as additional data from GDR4, expected 02 December 2026, that will expand observations from 34 to 66 months. With GDR4, unresolved sources in \textit{Hipparcos} and GDR3 may be resolved, and the release of epoch astrometry and RVs will lead to a better understanding of unresolved companions. With the release of this paper, results from the Wide Field Survey portion of the RKSTAR Project are now available to the community. Using this catalog for the target list, the RECONS team is carrying out a Speckle Survey \citep{2026AAS...24721108H} to reveal companions at angular separations and contrasts below the limits of \textit{Gaia} and \textit{Hipparcos}. The Radial Velocity Survey uses the CHIRON spectrograph on the CTIO/SMARTS 1.5m telescope \citep{2013PASP..125.1336T, 2021AJ....162..176P} on a subset of K dwarfs from RKSTAR to reveal hidden companions with precision more than ten times better than that offered by \textit{Gaia} for K dwarfs \citep{2021AJ....162..176P}. Spectra obtained with R$\sim$80000 are also used for the Characterization Survey to search for the most hospitable environments around K dwarfs for life \citep{2026AJ....171..175H}. As they are discovered, companions to RKSTARs will be incorporated into future editions and provided to the community as a comprehensive resource for future astrophysical studies and exoplanet surveys. Future editions of RKSTAR, in concert with the RMSTAR catalog, will allow the lowest mass stars of the solar neighborhood to be characterized in a more complete manner than ever before.

\vspace{-0.3cm}
\section{Acknowledgements}

First and foremost, we want to thank additional members of the RECONS team for the countless hours of help provided to create the RKSTAR catalog, in tandem with the RMSTAR effort. In particular, we thank Andrew Couperus, Aman Kar, Ken Slatten, Eliot Vrijmoet, and Jennifer Winters, each of whom has been invaluable to the overall effort to explore, characterize, and catalog nearby K and M dwarfs. We also thank the anonymous reviewer for their insightful comments to this work. This work has been supported by the RECONS Institute, NSF grants AST-1910130 and AST-2510383, NASA grant 22-XRP22\_2-0187, Georgia State University, and via observations made at the SMARTS Observatory.

This research has made use of several astronomical catalogs and databases, including the Washington Double Star (WDS) Catalog maintained at the US Naval Observatory; the Set of Identifications, Measurements and Bibliography for Astronomical Data (SIMBAD) database, operated at the Centre de Données astronomiques de Strasbourg (CDS), France; and NASA’s Astrophysics Data System. This work has made use of data from the European Space Agency (ESA) mission {\it \textit{Gaia}} (\url{https://www.cosmos.esa.int/Gaia}), processed by the {\it \textit{Gaia}} Data Processing and Analysis Consortium (DPAC, \url{https://www.cosmos.esa.int/web/Gaia/dpac/consortium}). Funding for the DPAC has been provided by national institutions, in particular the institutions participating in the {\it \textit{Gaia}} Multilateral Agreement. This work has also made use of data from the European Space Agency (ESA) mission {\it \textit{Hipparcos}} (\url{https://www.cosmos.esa.int/web/hipparcos/catalogues}).

\facilities{CTIO:0.9m}

\appendix

\section{Systems Worthy of Note} \label{sec:worthyofnote}

All systems listed in this Appendix are in RKSTAR. 

{\bf RKS1122$-$2446:} Quadruple, also known as HD 98800. A and B are separated by 0$\farcs$54, the smallest angular separation found in RKSTAR, and each is a spectroscopic binary --- A is a single-lined binary with P = 262.2d and B is a double-lined binary with P = 315.2d \citep{1995ApJ...452..870T}. The system is part of the young TW Hya association \citep{2023AJ....165..269L}. The combination of close multiples and youth elevate the system on the HR diagram. A has a fainter $M_G$ value than B in RKSTAR, but A is brighter in $G$ than B because of different parallaxes. The GDR3 parallaxes have large errors due to the small separation between the two components: A has $\pi$ = 23.7521$\pm$0.3899 and B has $\pi$ = 20.0634$\pm$0.2859; both components also have high RUWE (A = 9.354, B = 6.669), IPDfmp (A = 97, B = 83), and no published radial velocities.

{\bf RKS1457$-$0618:} Also known as G 151-11, the RKSTAR name has been tweaked from $-$0619 to $-$0618 because this is the singular case in RKSTAR in which two primaries have the same first four digits of sexagesimal RA and DEC J2000 and this star was closer to DEC $-$06:18. Interestingly, these two primaries have nearly the same $M_G$ values, but they are not associated with each other because their parallaxes differ by 5 mas, their proper motions differ by hundreds of mas/yr, and their RVs differ by more than 100 km/s.

{\bf RKS1715$-$2636:} Triple system, also known as 36 Oph, in which AB are separated by 5\arcsec~and AB-C are separated by 734\arcsec. We retain historical designations, but note a slight photometry inversion between A and B: A has $G = 4.831$ and $M_G = 5.958$, while B has $G$ = $4.829$ and $M_G = 5.957$.

{\bf RKS1718$-$3459:} Triple system, also known as HD 156384. AB is one source with no astrometric solution in \textit{Gaia} but is available in \textit{Hipparcos} with high error, so it is included in RKSTAR.  Component C is 32\arcsec~distant and has a parallax in GDR3 placing the system at 7.2 pc.  AB is plotted in Figure \ref{plot:HRd}, but the errorneous $M_G$ = 7.564 and $BP-RP$ = 1.111 place it far below the main sequence.  This source likely has problematic photometry in GDR3, due to only having 2--3 blended/contaminated $BP$ and $RP$ observations.

{\bf RKS2203$-$5647:} Also known as eps Ind. This is a nearby K dwarf at 3.6 pc with a pair of close brown dwarfs, B and C, separated by 402\arcsec~(about 1500 AU) from the primary star. B and C are unresolved in \textit{Gaia} with one set of astrometry included in this version of RKSTAR. 

\section{Reasons for Removal} \label{sec:removals}

This Appendix summarizes the reasons that K dwarfs within 50 pc were not included in RKSTAR. Table \ref{tab:removals} shows examples for each reason, as discussed in $\S$\ref{sec:weed}, including being bound to higher mass stars with $M_G$ $<$ 5.5, having white dwarfs as the original primaries in the systems, and K dwarfs that are companions to primaries beyond 50 pc. Young M dwarfs and stars with poor parallaxes were found from by-eye investigations of sources above or below the main sequence, and SBX was used to identify K dwarfs with unresolved white dwarf companions.

\begin{deluxetable}{c c c l}[h]
\tablecaption{Examples of Candidate K Dwarf Primaries Removed from RKSTAR}\label{tab:removals}
\tablehead{
  \colhead{\textit{Gaia}  DR3 ID} & 
  \colhead{RA (J2000)} &
  \colhead{Dec (J2000)} &
  \colhead{Reason for removal}
}
\startdata
390973248078177792  & 00:30:41.93 & $+$47:30:08.7 & higher mass primary; $M_G$ = $4.741$, $BP-RP$ = $0.815$ \\
4937000898856156288 & 02:10:25.92 & $-$50:49:25.5 & white dwarf primary; $M_G$ = $12.922$, no $BP$/$RP$; a $\gtrapprox$ 28 AU \cite{2013MNRAS.430..652F} \\
2497893575661497856 & 02:53:31.33 & $-$00:34:08.0 & white dwarf primary; $M_G$ = $12.948$, $BP-RP$ = $0.369$ \\
43789772861265792   & 03:50:24.97 & $+$17:14:47.4 & white dwarf primary; $P_{orb}$ = 12.5 hr \cite{2006MNRAS.367.1699H} \\
3880785530720066048 & 10:08:12.79 & $+$11:59:49.1 & companion to Regulus; no $G$ mag available in GDR2/GDR3 \\
5398663566249861120 & 11:31:55.26 & $-$34:36:27.2 & T Tauri M dwarf; $M_G$ = $6.958$, $BP-RP$ = $2.396$ \\
6033330917999161344 & 17:02:09.10 & $-$27:18:26.5 & K dwarf primary beyond 50 pc; $\pi$ = $19.670$, $M_G$ = $7.763$, $BP-RP$ = $2.156$ \\
6794047652729200640 & 20:45:09.53 & $-$31:20:27.2 & AU Mic, known M dwarf; $M_G$ = $7.906$, $BP-RP$ = $2.111$ \\
6536790454707565568 & 23:21:57.91 & $-$40:10:27.7 & bad parallax, atypical color for a K dwarf; $M_G$ = $6.761$, $BP-RP$ = $0.658$ \\
\enddata

\tablecomments{This table is available in its entirety in machine-readable form.}

\end{deluxetable}
\vspace{-2pt}



\bibliography{bib}{}
\bibliographystyle{aasjournal}
\end{document}

%% file: RKSTAR.tex
%
%

\startlongtable
\begin{deluxetable*}{llllrrr}
\tabletypesize{\scriptsize}
\tablecaption{List of Columns in RKSTAR 2026 \label{tab:rksex}}
\tablehead{\colhead{Index}          &
	   \colhead{Units}               &
	   \colhead{Column Name}   &
    \colhead{Description}
	   }
\startdata
1  &          & \textbf{char}      & Primary $=$ p, Gaia Companion $=$ g                      & p            & p            & g            \\
2  &          & \textbf{RKS}       & RKSTAR Name                                              & RKS0637-0025 & RKS1512+3939 & RKS1512+3939\\
3  &          & \textbf{cmp}       & Component                                                &              & A            & B          \\
4  & mag      & \textbf{MG}        & Absolute Gaia Magnitude                                  & 5.828       & 5.943       & 10.124      \\
5  &          & \textbf{num\_st}   & Number of Stars in the System                            & 1            & 2            &              \\
6  &          & \textbf{f\_RUWE}   & RUWE Flag                                                & FALSE        & FALSE        & FALSE        \\
7  &          & \textbf{f\_IPDfmp} & IPDfmp Flag                                              & TRUE        & FALSE        & FALSE        \\
8  &          & \textbf{f\_e\_RV}  & RV error Flag                                            & TRUE        & FALSE        & FALSE         \\
9  &          & \textbf{f\_NSS}    & NSS Flag                                                 & FALSE        & FALSE        & FALSE        \\
10 & hh:mm:ss.ss & \textbf{RAJ2000}   & Right Ascension (J2000.0)                                & 06 37 23.13   & 15 12 17.77   & 15 11 51.47   \\
11 & dd:mm:ss.s & \textbf{DECJ2000}  & Declination (J2000.0)                                    & $-$00 25 49.5&$+$39 39 20.8 &$+$39 33 02.1 \\
12 & mas/yr   & \textbf{muRA}      & Proper Motion in RA                                      & 4.907    & 96.444      & 96.187      \\
13 & mas/yr   & \textbf{e\_muRA}   & Uncertainty in Proper Motion in RA                       & 0.052        & 0.015        & 0.013        \\
14 & mas/yr   & \textbf{muDEC}     & Proper Motion in Dec                                     &119.671     & $-$154.737  & $-$154.277  \\
15 & mas/yr   & \textbf{e\_muDEC}  & Uncertainty in Proper Motion in Dec                      & 0.049        & 0.019        & 0.017        \\
16 & mas      & \textbf{pi}        & Parallax                                                 & 20.7666      & 33.2023      & 33.2582      \\
17 & mas      & \textbf{e\_pi}     & Uncertainty in Parallax                                  & 0.0535       & 0.0169       & 0.015       \\
18 &          & \textbf{r\_ast}    & Reference for Astrometry                                 & Gai22        & Gai22        & Gai22       \\
19 &          & \textbf{map}       & Configuration of Multiple Components                     &              &              & AB          \\
20 & arcsec   & \textbf{sep}       & Separation of Multiple Components                        &              &              & 485.61        \\
21 & deg      & \textbf{PA}        & Position Angle of Multiple Components                    &              &              & 218.8        \\
22 & & \textbf{RUWE}      & Renormalized Unit Weight Error                           & 3.874        & 0.906        & 1.261      \\
23 & 0/100    & \textbf{IPDfmp}    & IPD fraction of multiple peaks                           & 0            & 0            & 0              \\
24 & km/s     & \textbf{RV}        & Radial Velocity                                          & 29.55        & -16.04       & -15.1             \\
25 & km/s     & \textbf{e\_RV}     & Uncertainty in Radial Velocity                           & 0.46         & 0.13         & 0.47             \\
26 &          & \textbf{NSS}       & Gaia Non-Single Star tables flag                         & 0            & 0            & 0            \\
27 & mag      & \textbf{G}         & G Band Magnitude                                         & 9.241       & 8.337       & 12.515      \\
28 &          & \textbf{r\_G}       & Reference for G Band Magnitude                                         & Gai22       & Gai22       & Gai22      \\
29 & mag      & \textbf{BP}        & BP Magnitude                                             & 9.694       & 8.781       & 13.831      \\
30 &          & \textbf{r\_BP}       & Reference for BP Magnitude                                         & Gai22       & Gai22       & Gai22      \\
31 & mag      & \textbf{RP}        & RP Magnitude                                             & 8.619       & 7.725       & 11.380       \\
32 &          & \textbf{r\_RP}       & Reference for RP Magnitude                                         & Gai22       & Gai22       & Gai22      \\
33 & mag      & \textbf{BP-RP}     & BP-RP Color                                              & 1.075        &  1.056       & 2.450        \\
34   & &
  \textbf{GDR3\_ID} &
  Gaia DR3 Source Identifier &
  \multicolumn{1}{r}{3119408431824316288} &
  \multicolumn{1}{r}{1391679909118786176} &
  \multicolumn{1}{r}{1391673002811376512} \\
35 &          & \textbf{HIP\_ID}   & Hipparcos Source Identifier  &                            &   074396     &              \\
\enddata
\tablecomments{Column Names and Units for parameters included in the RKSTAR 2026 catalog are listed vertically to fit on the page. One example of a single star and one example of a binary with two stars are shown. This table is available in its entirety in machine-readable form.}
\end{deluxetable*}